\documentclass[aps,pra,twocolumn,superscriptaddress,floatfix,nofootinbib,amsmath,amssymb,longbibliography]{revtex4-2}

\usepackage{graphicx}

\usepackage{calc}

\newcommand{\xr}[1]{\xrightarrow{\ \makebox[\widthof{$\operatorname{PREP}$}][c]{$#1$}\ }}
\usepackage{braket}
\usepackage{amsthm}

\usepackage{tikz}
\usetikzlibrary{quantikz}
\usetikzlibrary{patterns, positioning, arrows.meta}

\usepackage[compat=0.6]{yquant}
\useyquantlanguage{groups}
\usetikzlibrary{fit,quotes,positioning}
\pgfdeclareshape{yquant-multictrlshape}{
	\inheritsavedanchors[from=yquant-circle]
	\foreach \anc in {center, north, north east, east, south east, south, south west, west, north west} {
		\inheritanchor[from=yquant-circle]{\anc}
	}
	\inheritanchorborder[from=yquant-circle]
	\backgroundpath{
		\pgfpathmoveto{\pgfqpoint{-0.707107\dimexpr\xradius\relax}{-0.707107\dimexpr\yradius\relax}}
		\pgfpathlineto{\pgfqpoint{0.707107\dimexpr\xradius\relax}{0.707107\dimexpr\yradius\relax}}
		\pgfpathellipse{\pgfpointorigin}
		{\pgfqpoint{\xradius}{0pt}}
		{\pgfqpoint{0pt}{\yradius}}
	}
	\inheritclippath[from=yquant-circle]
}
\yquantset{multictrl/.style={every control/.style={shape=yquant-multictrlshape,radius=1.05mm}}}

\newtheorem{theorem}{Theorem}
\newtheorem{lemma}{Lemma}

\usepackage[hidelinks]{hyperref}
\usepackage{xurl}

\begin{document}

\title{Dictionary-based block-encoding for block-sparse matrices}

\author{Yuhao Song}
\author{Chunlin Yang}
\author{Hongmei Yao}\email{hongmeiyao@163.com}
\author{Zhaobing Fan}
\affiliation{School of Mathematical Sciences, Harbin Engineering University, Harbin 150001, China}

\begin{abstract}
Most existing block-encoding protocols are element-wise and do not exploit the block structure of the matrix.
Recently, a method has been proposed that can transform a classical differential equation into a Schr\"odinger-like equation whose Hamiltonian, under a suitable partition, has only diagonal non-zero blocks. Inspired by such Hamiltonians, we develop two dictionary-based
block-encoding protocols that exploit this structure, classifying its
non-zero blocks either by the encodings of the blocks or by their subnormalizations. For diagonal blocks both
protocols reach a subnormalization given by the sum over keys, where each key contributes the common spectral norm of the blocks it collects. We prove this subnormalization bound and verify the encodings numerically for the wave equation for acoustic pressure and for
Laplace's tidal equation, the first protocol giving the lower subnormalization and the second
the lower complexity. Both block-encodings thus yield a compact input model for the Hamiltonians with diagonal non-zero blocks that arise from discretized PDEs.
\end{abstract}

\maketitle

\section{Introduction}\label{section: introduction}

Some quantum algorithms have offered speedups for classically hard problems, from Shor's factoring algorithm~\cite{Shor1999PolynomialTime} and Grover's search~\cite{STOC-1996-Grover} to the quantum algorithms for linear systems~\cite{harrow2009quantum,childs2017quantum}. Differential equations are a major application, for which two families of quantum methods have been developed. Variational methods train a parameterized circuit by minimizing a cost function that encodes the equation~\cite{lubasch2020variational,kyriienko2021solving,bravoprieto2023variational}; non-variational ones discretize the equation and then simulate the semidiscretized system~\cite{berry2014high,berrycosta2017quantum} or apply quantum spectral methods to the discrete operator~\cite{childs2020quantum}. Both families require the discretized operator to be loaded efficiently into the quantum computer, that is, an efficient input model.

For time-dependent problems one simulates the Hamiltonian directly~\cite{lloyd1996universal,hatano2005finding,lloyd2014quantum,berry2015hamiltonian}, which requires the Hamiltonian in a form that a quantum circuit can use. Block-encoding provides such a form: it embeds a matrix $B\in\mathbb{C}^{2^n\times2^n}$ into a unitary $U_B$ that acts on the $n$ data qubits and $a$ ancilla qubits, with
\begin{equation*}
    \left(\bra{0}^{\otimes a} \otimes I\right) U_B\left(\ket{0}^{\otimes a} \otimes I\right)=\frac{B}{\alpha},
\end{equation*}
where the subnormalization $\alpha$ scales $B$ so that $\|B/\alpha\|\le 1$ and the encoding is approximate up to an error $\epsilon$. Qubitization and quantum signal processing~\cite{low2019hamiltonian,zhang2022quantum}, or linear combinations of unitaries~\cite{childs2012hamiltonian}, convert the encoding into Hamiltonian simulation and, through it, into solvers of differential equations~\cite{jin2024quantum}; the cost is governed by $\alpha$, which fixes the number of queries, and by the circuit depth of $U_B$, which fixes the time of each query.

Block-encoding is also the input model of the quantum singular value transformation~\cite{gilyen2019quantum}, which unifies Hamiltonian simulation, quantum linear algebra and amplitude amplification~\cite{brassard2002quantum} in a single circuit primitive~\cite{martyn2021grand}, so that the cost of an encoding propagates to the cost of the algorithm. The constructions differ by matrix class. For dense matrices, FABLE~\cite{Camps2022FABLE} builds the circuit from the matrix entries, and block encodings also underlie approximate circuit synthesis~\cite{camps2020approximate}; for general matrices, the binary-tree block-encoding (BITBLE)~\cite{li2026bitble} uses $O(n)$ ancilla qubits at normalization $\|A\|_F$ and computes all its parameters in $O(n^22^n)$ time. For sparse matrices, an encoding combines state-preparation oracles for the values with index oracles that locate the non-zero positions; the index oracles are usually realized by quantum random access memory~\cite{giovannetti2008quantum} or by data structures built on it~\cite{kerenidis2017quantum}, and the state preparation can be arithmetic-free~\cite{sanders2019black}. When the matrix has arithmetical structure, preamplification lets S\"underhauf et al.~\cite{2024QuantumSunderhauf} reduce the subnormalization. A dictionary-based encoding of sparse matrices with low subnormalization and circuit depth was given in~\cite{yang2025dictionary}, and for block matrices, Nguyen et al.~\cite{nguyen2022block} encoded a class of kernel matrices.

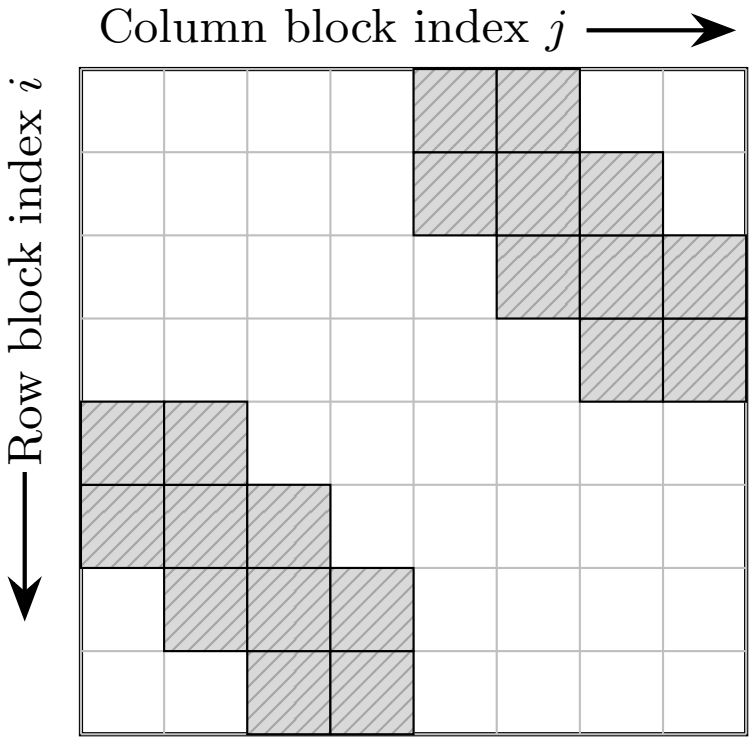
\begin{figure}[htbp]
\centering
\begin{tikzpicture}[scale=0.55, every node/.style={font=\small}]
  
  \draw[thick] (0,0) rectangle (8,8);
  
  \def\bs{1} 
  
  \foreach \x in {0,1,...,8} {
    \draw[gray!50, thin] (\x,0) -- (\x,8);
    \draw[gray!50, thin] (0,\x) -- (8,\x);
  }
  
  \node[above, anchor=south west] (col-label) at (0,8) {Column block index $j$};
  \draw[-{Stealth[length=3mm]}, thick] (col-label.east) -- ++(1.8,0);

  \node[left, anchor=north east, inner sep=1pt] (row-label) at (-0.4,8) 
       {\rotatebox{90}{Row block index $i$}};
  \draw[-{Stealth[length=3mm]}, thick] (row-label.south) -- ++(0,-1.8);
  
  \foreach \i/\j in {0/2, 0/3, 1/1, 1/2, 1/3, 2/0, 2/1, 2/2, 3/0, 3/1, 4/6, 4/7, 5/5, 5/6, 5/7, 6/4, 6/5, 6/6, 7/4, 7/5} 
  {
    \fill[gray!30] (\j*\bs, \i*\bs) rectangle +(\bs,\bs);
    \draw[pattern=north east lines, pattern color=gray!70] (\j*\bs, \i*\bs) rectangle +(\bs,\bs);
  }
  
\end{tikzpicture}
\caption{Structure of $\hat H$ corresponding to the one-dimensional wave equation for acoustic pressure when central finite difference method is applied to space direction. The figure shows an example when the size of $H_1$ and $H_2$ is $8\times8$. Grey blocks denote non-zero blocks, each of which is a diagonal matrix (the non-zero blocks need not be equal), and blank blocks are all zero blocks.\label{figure H_structure}}

\end{figure}

Recently, a method called Schr\"odingerization~\cite{jin2024quantum} has provided a new route to solving differential equations with quantum algorithms.
This method maps a linear PDE to a Schr\"odinger-like equation
with Hamiltonian
\begin{equation*}
    \hat H=H_1\otimes D_\mu-H_2\otimes I ,
\end{equation*}
where $H_1,H_2$ carry the sparse structure and $D_\mu,I$ are diagonal; partitioned accordingly,
every non-zero block is diagonal,
\begin{equation*}
    \hat H_{ij}=(H_1)_{ij}D_\mu-(H_2)_{ij}I ,
\end{equation*}
as illustrated in Fig.~\ref{figure H_structure}.

Element-wise encodings do not exploit some special block structures such as those in the example above. We propose two dictionary-based block-encoding protocols that exploit this structure, and verify the correctness of both protocols on two classical differential equations. In our algorithms, the non-zero blocks are stored in a dictionary: the Keys carry the classification of the blocks, and the Values store the subnormalizations together with the positions of the blocks, i.e., their row and column indices. In our protocols, each sub-block is first given an encoding of its own, and suitable oracles are then used to unify their subnormalizations and to record their positions. The two protocols differ in whether the keys group blocks by subnormalization or by their encoding.

\begin{itemize}
\item \emph{Classification by subnormalization.} Blocks sharing the same subnormalizations form common keys; combining $\operatorname{PREP}$ and $\operatorname{UNPREP}$ with a column-to-row oracle $O_{1,c}$, a row-to-column oracle $O_{1,r}$ and the controlled block-encoding $U$ gives a block-encoding with subnormalization $\sum_{l=0}^{s_0-1}|A_l|$ (Theorem~\ref{theorem: block-encoding of block-sparse matrix with sub}). The control qubits of $U$ lie in the row and column index registers, so their number is determined by the numbers of block rows and columns.
\item \emph{Classification by the encodings of the blocks.} Blocks that are equal as matrices share one encoding, so they form common keys and a single encoding $U_l$ serves the whole key and the control qubits of the controlled block-encoding lie in the key register (Theorem~\ref{theorem block-encoding with classification of blocks}). The subnormalization $\bar\alpha=\sum_{l=0}^{s_0-1}|A_l|$ is larger because the partition is finer, but since the number of keys is usually smaller than the number of block rows and columns, the complexity of the algorithm is reduced (Theorem~\ref{theorem complexity of block-encoding with classification of blocks}).
\end{itemize}

The remainder of the paper is organized as follows. Section~\ref{section blockencoding with sub} introduces the dictionary data structures and the two block-encoding protocols, Section~\ref{section implementations} implements the oracles that they invoke, and Section~\ref{section complexity with sub} analyses their size and depth for the diagonal-block encoding of the blocks. Section~\ref{section application} reports the numerical experiments on the wave equation for acoustic pressure and on Laplace's tidal equation, and Section~\ref{section conclusion} concludes. The Qiskit implementation of both protocols, and the scripts that reproduce the numerical results, are available at \url{https://github.com/syh123456-sys/Dictionary-base-Block-encoding-for-block-matrices}.

\section{Dictionary structures and the two block-encoding protocols}\label{section blockencoding with sub}

This section presents the two dictionary-based block-encoding protocols. Here $w\equiv\lceil\log s_0\rceil$ is the width of the key register, with $s_0$ the number of dictionary keys. Section~\ref{subsection dictionary data structure with sub} introduces the dictionary data structure, which classifies the non-zero blocks by their subnormalizations, constructs the corresponding block-encoding and proves that it realizes $B$ with subnormalization $\sum_{l=0}^{s_0-1}|A_l|$. Section~\ref{section blockencoding with encoding of each block} refines the classification from the subnormalization to the encoding of the block itself, so that one encoding $U_l$ serves every block of a key, while the subnormalization keeps the same form.

\subsection{Dictionary data structure and block-encoding with classification by subnormalizations}\label{subsection dictionary data structure with sub}

We first introduce the dictionary data structure defined by subnormalization. A dictionary data structure is a collection of Key-Value pairs. The Keys are non-negative integers, referred to with $l$ and $m$ in this paper, and the Values are triplets consisting of values and indexes of elements,
$$
\text{(element value, row index, column index)}.
$$

All triplets with the same key share the same element value, referred to by $A_l=|A_l|e^{\imath\varphi_l}$. The value of different $A_l$ may also be the same. That means that occurrences of the same value within a single row or column may be labeled by distinct keys. Let $S_{c}(l)$  be defined as the set that includes all column indices of the $l$-th data value, and let $c_l(j)$ be defined as an injective data function that maps column indices $j$ to corresponding row indices. 

We use two dictionary data structures to encode block matrices. Suppose that there is a block matrix $B=\Sigma_{i,j}\ket{i}\bra{j}\otimes B_{ij}$, where $i,j\in {0,1,\dots,2^t-1}$ and every $B_{ij}$ is a $2^r\times2^r$ matrix with $r+t=n$. Every $B_{ij}$ has a corresponding
 $(\beta_{ij},a,\epsilon)$-block-encoding $U_{ij}$, i.e.\ a unitary acting on $r+a$ qubits, $a$ of which are ancillas, such that $\big\|\bra{0}^{\otimes a}U_{ij}\ket{0}^{\otimes a}-B_{ij}/\beta_{ij}\big\|\le\epsilon$. We replace the role of element values in the above structure with subnormalization $\beta_{ij}$, and the triplets become
 \begin{center}
\small (subnormalization, block row index, block column index).
\end{center}
The symbols $i,j,c_l (j),S_c(l)$ in the following tables all represent block indices. The dictionary data structure is shown in Table~\ref{table: dictionary data structure c_l (j),S_c(l) with sub}.
\begin{table}[htbp]
    \small
    \caption{Dictionary data structure with $c_l (j),S_c(l)$.}
    \label{table: dictionary data structure c_l (j),S_c(l) with sub}
    \begin{ruledtabular}
        \begin{tabular}{cc}
            \textbf{Keys} & \textbf{Values} \\
            \hline
            0 & $\left\{(\beta_{ij},i,j) : \beta_{ij} = A_0, (i,j)\in\left(c_{0}(j),S_{c}(0)\right) \right\}$ \\
            1 & $\left\{(\beta_{ij},i,j) : \beta_{ij} = A_1, (i,j)\in\left(c_{1}(j),S_{c}(1)\right) \right\}$ \\
            2 & $\left\{(\beta_{ij},i,j) : \beta_{ij} = A_2, (i,j)\in\left(c_{2}(j),S_{c}(2)\right) \right\}$ \\
            \vdots & \vdots \\
        \end{tabular}
    \end{ruledtabular}
\end{table}

\begin{table}[htbp]
    \small
    \caption{Dictionary data structure with $S_r(m),r_m(i)$.}
    \label{table: dictionary data structure S_r(m),r_m(i) with sub}
    \begin{ruledtabular}
        \begin{tabular}{cc}
            \textbf{Keys} & \textbf{Values} \\
            \hline
            0 & $\left\{(\beta_{ij},i,j) : \beta_{ij} = A_0, (i,j)\in\left(S_{r}(0),r_{0}(i)\right) \right\}$ \\
            1 & $\left\{(\beta_{ij},i,j) : \beta_{ij} = A_1, (i,j)\in\left(S_{r}(1),r_{1}(i)\right) \right\}$ \\
            2 & $\left\{(\beta_{ij},i,j) : \beta_{ij} = A_2, (i,j)\in\left(S_{r}(2),r_{2}(i)\right) \right\}$ \\
            \vdots & \vdots \\
        \end{tabular}
    \end{ruledtabular}
\end{table}

Another dictionary data structure, which is shown in Table~\ref{table: dictionary data structure S_r(m),r_m(i) with sub}, is defined with $S_{r}(m)$, the set that includes all row indices of the $m$-th data value, and $r_m(i)$, an injective data function that maps row indices $i$ to corresponding column indices. 

The keys in tables above are assigned in two steps. First, non-zero blocks are grouped by their subnormalizations: two blocks $(i,j)$ and $(i',j')$ belong to the same value class if and only if $\beta_{ij}=\beta_{i'j'}=v$. Second, each value class is refined into keys that are partial permutations of the block indices,
i.e.\ a key may contain neither two blocks sharing a block-row index nor two blocks sharing a block-column index; equivalently, within a key any two entries of the triplet $(\beta_{ij},i,j)$ determine the third, and the induced maps $c_l:S_c(l)\to S_r(l)$ and $r_l:S_r(l)\to S_c(l)$ are mutually inverse bijections. The subnormalization set therefore consists of exactly $s_0$ keys, the $l$-th key carrying the common value $A_l=v$, and the two tables are nothing but the column view and the row view of this single partition, so that $O_{1,c}$, $O_{1,r}$, $\operatorname{PREP}$ and $\operatorname{UNPREP}$ in Theorem~\ref{theorem: block-encoding of block-sparse matrix with sub} all refer to one and the same
key set $\{0,\dots,s_0-1\}$. 

In this section, with the oracles below, we implement the encoding of $B=\Sigma_{i,j}\ket{i}\bra{j}\otimes B_{ij}$:
\begin{itemize}
    \item State Preparation: The oracles $\operatorname{PREP}$ and $\operatorname{UNPREP}$ perform the amplitude encoding of the data values $\{A_l\}_{l=0}^{s_0-1}$ stored in the dictionary to unify all subnormalizations;
    \item Column-to-Row Index Mapping: The oracle $O_{1,c}$ implements the column-to-row injective function $c_l: j \mapsto c_l(j)$ for $l\in[0,s_0-1]$, $j\in S_c(l)$ to input the row indices of the blocks;
    \item Row-to-Column Index Mapping: The oracle  $O_{1,r}$ implements the row-to-column injective function $r_m: i \mapsto r_m(i)$ for $m\in[0,s_0-1]$, $i\in S_r(m)$ to input the column indices of the blocks,
\end{itemize}

\begin{theorem}\label{theorem: block-encoding of block-sparse matrix with sub}
    Suppose that a block matrix $B=\Sigma_{i,j}\ket{i}\bra{j}\otimes B_{ij}$ is block-sparse, with a dictionary data structure with $s_0$ keys as stated in Table~\ref{table: dictionary data structure c_l (j),S_c(l) with sub} and~\ref{table: dictionary data structure S_r(m),r_m(i) with sub}. If there exists index oracles $O_{1,c}$, $O_{1,r}$ such that
    \begin{equation*}
        \begin{aligned}
        &O_{1,c}\ket{l}_{\mathrm{idx}}\ket{0}_{\mathrm{del}_0}\ket{0}^{\otimes t}\ket{j}\\
        = &\begin{cases}
        \ket{l}_{\mathrm{idx}}\ket{0}_{\mathrm{del}_0}\ket{c_l(j)}\ket{j},\\
        \qquad\text{if } l \in\left[0, s_0-1\right] \text{ and } j \in S_c(l),\\[5pt]
        \ket{l}_{\mathrm{idx}}\ket{1}_{\mathrm{del_0}}\ket{0}^{\otimes t}\ket{j},\\
        \qquad\text{if } l \in\left[s_0, 2^{w}-1\right] \text{ or } j \notin S_c(l),
        \end{cases}
        \end{aligned}
    \end{equation*}

    \begin{equation*}
        \begin{aligned}
        &O_{1,r}\ket{m}_{\mathrm{idx}}\ket{0}_{\mathrm{del}_1}\ket{0}^{\otimes t}\ket{i}\\
        = &\begin{cases}
        \ket{m}_{\mathrm{idx}}\ket{0}_{\mathrm{del}_1}\ket{r_m(i)}\ket{i},\\
        \qquad\text{if } m \in\left[0, s_0-1\right] \text{ and } i \in S_r(m),\\[5pt]
        \ket{m}_{\mathrm{idx}}\ket{1}_{\mathrm{del_1}}\ket{0}^{\otimes t}\ket{i},\\
        \qquad\text{if } m \in\left[s_0, 2^{w}-1\right] \text{ or } i \notin S_r(m),
        \end{cases}
        \end{aligned}
    \end{equation*}
    and two state preparation oracles $\operatorname{PREP}$, $\operatorname{UNPREP}$ such that
    \begin{equation}\label{eq prep}
        \begin{split}
        &\operatorname{PREP}|0\rangle_{\mathrm{idx}}^{\otimes w}\\
        = &\frac{1}{\sqrt{\sum_{l=0}^{s_0-1}\left|A_l\right|}}\ \sum_{l=0}^{s_0-1} \sqrt{|A_l|}\ket{l}_{\mathrm{idx}}\\
         &+\frac{1}{\sqrt{\sum_{l=0}^{s_0-1}\left|A_l\right|}}\sum_{l=s_0}^{2^{w}-1} 0\ket{l}_{\mathrm{idx}},
        \end{split}
    \end{equation}   
    \begin{equation}\label{eq unprep}
        \begin{split}
        &\operatorname{UNPREP}^{\dagger}|0\rangle_{\mathrm{idx}}^{\otimes w}\\
        = &\frac{1}{\sqrt{\sum_{l=0}^{s_0-1}\left|A_l\right|}}\ \sum_{l=0}^{s_0-1}\sqrt{|A_l|}\,e^{-\imath\varphi_l}|l\rangle_{\mathrm{idx}}\\
         &+\frac{1}{\sqrt{\sum_{l=0}^{s_0-1}\left|A_l\right|}}\sum_{l=s_0}^{2^{w}-1} 0|l\rangle_{\mathrm{idx}},
        \end{split}
    \end{equation}
    then one can implement a $(\sum_{l=0}^{s_0-1}\left|A_l\right|, w+2+t+a, \sqrt{d_c d_r}\varepsilon)$-block-encoding of $B$ where $d_c$, $d_r$ are respectively the sparsity of the block-column and block-row, with one use of each of $U$, $\operatorname{PREP}$, $\operatorname{UNPREP}$, $O_{1,c}$, $O_{1,r}$ and $O(t)$ additional one- and two-qubit elementary gates.
\end{theorem}

\begin{proof}
    Observe that 
    \begin{equation*}
         \begin{split}
         &\widetilde{U}\\
         = &(\operatorname{PREP}\otimes I_{2+2t+r+a})(O_{1,c}\otimes I_{r+a})\\
          &\times(I_{w+2}\otimes U)(I_{w+2}\otimes \mathrm{SWAP}\otimes I_{r+a})\\
          &\times(O_{1,r}^{\dagger}\otimes I_{r+a})(\operatorname{UNPREP}\otimes I_{2+2t+r+a}),
         \end{split}
    \end{equation*}
    is the desired encoding. Figure~\ref{figure: dictionary sparse block matrix block-encoding with sub} shows the construction of block-encoding with the oracles mentioned in the theorem.

    \begin{figure*}[htbp]
    \centering
    \begin{tikzpicture}
        \begin{yquant}
            qubit {$\ket{0}^{\otimes w}_{idx}$} idx;
            qubit {$\ket{0}_{\mathrm{del}_0}$} del0;
            qubit {$\ket{0}_{del_1}$} del1;
            qubit {$\ket{0}^{\otimes t}$} 1;
            qubit {$\ket{j}$} j;
            qubit {$\ket{k}$} k;
            qubit {$\ket{0}^{\otimes a}$} 2;
            
            ["north:$t$" 
            {font=\protect\footnotesize, inner sep=0pt}]
            slash j;
            ["north:$t$" 
            {font=\protect\footnotesize, inner sep=0pt}]
            slash 1;
            ["north:$r$" 
            {font=\protect\footnotesize, inner sep=0pt}]
            slash k;
            ["north:$w$" 
            {font=\protect\footnotesize, inner sep=0pt}]
            slash idx;
            ["north:$a$" 
            {font=\protect\footnotesize, inner sep=0pt}]
            slash 2;
            hspace {5pt} -;
            box {$\operatorname{PREP}$} idx;
            hspace {5pt} -;
            [x radius=6mm] box {$O_{1,c}$} (j,1,del0,idx) ;
            hspace {5pt} -;
            [x radius=6mm] box {$U$} (j,1,k,2) ;
            hspace {5pt} -;
            box {$SWAP$} (j,1) ;
            hspace {5pt} -;
            [x radius=6mm] box {$O_{1,r}^{\dagger}$} (j,1,del1,idx) ;
            hspace {5pt} -;
            box {$\operatorname{UNPREP}$} idx;
            hspace {5pt} -;
            output {$\ket{i}$} j;
            hspace {5pt} -;
            output {$\ket{l}$} k;
            hspace {5pt} -;
            output {$\ket{0}^{\otimes t}$} 1;
            hspace {5pt} -;
            output {$\ket{0}^{\otimes a}$} 2;
            hspace {5pt} -;
            output {$\ket{0}^{\otimes w}_{idx}$} idx;
            hspace {5pt} -;
            output {$\ket{0}_{\mathrm{del}_0}$} del0;
            hspace {5pt} -;
            output {$\ket{0}_{del_1}$} del1;
        \end{yquant}
    \end{tikzpicture}
    \caption{Dictionary-based block-encoding of block-sparse matrix.}
    \label{figure: dictionary sparse block matrix block-encoding with sub}
    \end{figure*}
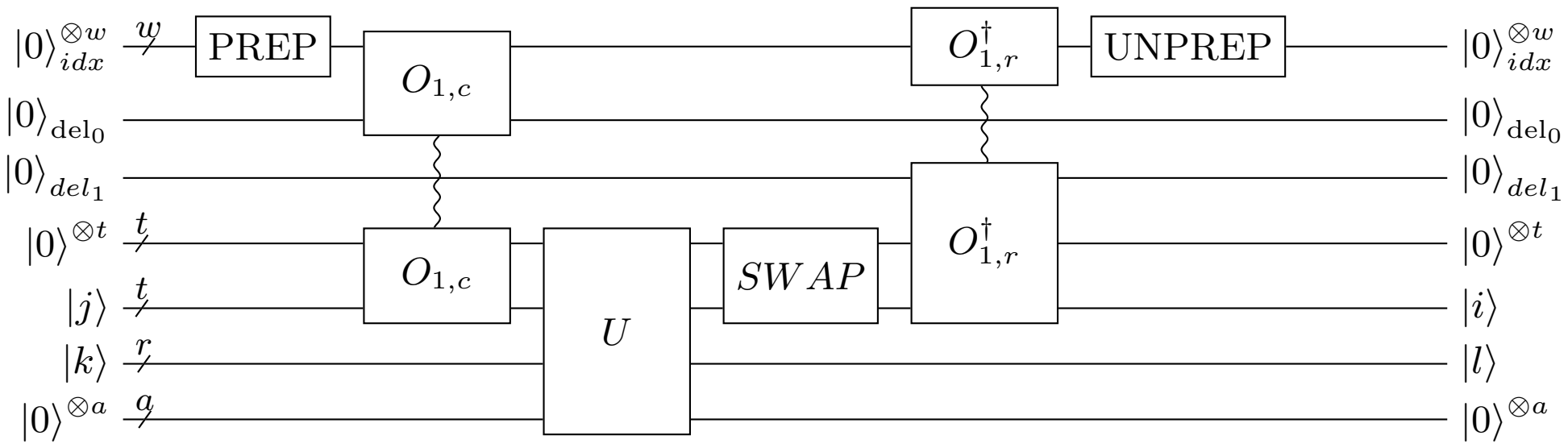

    Let $V=(\operatorname{PREP}\otimes I_{2+2t+r+a})(O_{1,c}\otimes I_{r+a})(I_{w+1}\otimes \mathrm{SWAP}\otimes I_{r+a})(O_{1,r}^{\dagger}\otimes I_{r+a})(\operatorname{UNPREP}\otimes I_{2+2t+r+a})$, and $\ket{\mathbf{0}}=\ket{0}^{\otimes w+2+t}$. Observe that 
    \begin{equation*}
    \begin{aligned}
        &\bra{\mathbf{0}}\bra{i}V\ket{\mathbf{0}}\ket{j}\\
        = &\frac{1}{\sum_{l=0}^{s_0-1}\left|A_l\right|}
        \Big(\sum_{m=0}^{s_0-1} \sqrt{|A_m|}\,e^{\imath\varphi_m}\bra{m}\bra{0}\bra{0}\bra{r_m(i)}\bra{i}\Big)\\
         &\times\Big(\sum_{l=0}^{s_0-1} \sqrt{|A_l|}\ket{l}\ket{0}\ket{0}\ket{j}\ket{c_l(j)}\Big)\\
        = &\frac{A_l}{\sum_{l=0}^{s_0-1}\left|A_l\right|}
        =\frac{\beta_{ij}}{\sum_{l=0}^{s_0-1}\left|A_l\right|},
    \end{aligned}
    \end{equation*}
    for $B_{ij}\neq0$ with $\beta_{ij}=A_l$, and zero otherwise.
    Note that $U=\Sigma_{ij}\ket{i}\ket{j}\bra{i}\bra{j}\otimes U_{ij}$ actually leaves the two t-qubit registers unchanged, so the following equation is satisfied,
    \begin{equation*}
        \begin{split}
        &\bra{\mathbf{0}}\bra{i}\widetilde{U}\ket{\mathbf{0}}\ket{j}\\
        = &\frac{1}{\sum_{l=0}^{s_0-1}\left|A_l\right|}\sum_{i,j\in{0,\cdots,2^t-1}} \ket{i} \bra{j} A_l U_{ij}.
        \end{split}
    \end{equation*}
    Leaving $\bar{\alpha}=\sum_{l=0}^{s_0-1}\left|A_l\right|$, one can prove that
    \begin{equation*}
    \begin{aligned}
      &\Big\|\bra{\mathbf{0}}\bra{i}\widetilde{U}\ket{\mathbf{0}}\ket{j}
       -\frac{1}{\bar{\alpha}}\Sigma_{i,j}\ket{i}\bra{j}\otimes B_{ij}\Big\|\\
      = &\frac{1}{\bar{\alpha}}\left\| \sum_{i, j: B_{i j} \neq 0}\ket{i}\bra{j} \otimes A_l\Big(\bra{0}^a U_{i j} \ket{0}^a-\frac{B_{i j}}{A_l}\Big) \right\| \\
      \leq &\frac{\sqrt{d_c d_r}}{\bar{\alpha}}\max _{i, j: B_{i j} \neq 0} A_l \left\| \bra{0}^a U_{i j} \ket{0}^a-\frac{B_{i j}}{A_l} \right\|\\
      \leq &\frac{\sqrt{d_c d_r}}{\bar{\alpha}}\max_{l} A_l\,\varepsilon
       \leq \sqrt{d_c d_r}\,\varepsilon ,
     \end{aligned}
     \end{equation*}
     where the last step uses $A_l\le\bar{\alpha}$. The second step is valid because for the block-sparse matrix $B=\Sigma_{i,j}\ket{i}\bra{j}\otimes B_{ij}$, its operator norm is less than or equal to $\sqrt{d_c d_r}\max \|B_{ij}\|$ when the vector space adopts the Euclidean norm. 
\end{proof}

\subsection{Dictionary data structure and block-encoding with classification by the encodings of the blocks}\label{section blockencoding with encoding of each block}

The first protocol classifies the non-zero blocks by their subnormalizations: two blocks belong to the same value class whenever $\beta_{ij}=\beta_{i'j'}$, whether or not the blocks agree, and each such class is then refined into keys.
We now refine the classification from subnormalizations to the encodings of the blocks. A key collects the blocks that are equal as matrices, so that a single encoding $U_l$ serves every block of the key.

Restricting the partition in this way costs something and gains something. Because equal blocks have equal norms, every class of blocks with a common encoding is contained in a value class, so the resulting refinement into keys is finer and the subnormalization $\bar\alpha=\sum_{l}|A_l|$ is
never smaller than that of the first protocol. What is gained is the structure of the controlled block-encoding operator $U$: since all blocks of a key share one encoding, $U$ is controlled on the key register alone, i.e.\ on $w$ qubits rather than on the $2t$
block-position bits, and both the row-to-column oracle $O_{1,r}$ and the intermediate SWAP disappear from the circuit. 

The dictionary data structure is shown in Table~\ref{table: dictionary data structure with block}. Suppose that there is a block matrix $B=\Sigma_{i,j}\ket{i}\bra{j}\otimes B_{ij}$, where $i,j\in {0,1,\dots,2^t-1}$ and every $B_{ij}$ is a $2^r\times2^r$ matrix with $r+t=n$. The blocks $B_{ij}$ that are equal as matrices are grouped into a key $l$; their common matrix is denoted $\mathcal B_l$, and they share one $(\beta_l,a,\epsilon)$-block-encoding $U_l$ with $\beta_l=\|\mathcal B_l\|=A_l$; for every block of key $l$ we write $\beta_{ij}=\beta_l$. The controlled block-encoding $U$ becomes
\begin{equation}\label{equation Ublockclass}
U=\sum_{l=0}^{s_0-1}\ket{l}\!\bra{l}_{\mathrm{idx}}\otimes I_{1+t}\otimes U_l,
\end{equation}
where the control register is actually the idx-register. We keep the symbol $U$ for the controlled operator: in both protocols it is the same multi-controlled linear combination of the block unitaries, and only the control register differs. A single deletion flag $\mathrm{del}$ then suffices, since the oracle no longer produces the row index. The column index is part of the $n=r+t$ data qubits, and no separate $t$-qubit row-index ancilla is required; this is why the ancilla count of Theorem~\ref{theorem block-encoding with classification of blocks} is $w+1+a$, compared with $w+2+t+a$ in Theorem~\ref{theorem: block-encoding of block-sparse matrix with sub}.
\begin{table}[htbp]
    \small
    \caption{Dictionary data structure with classification by the encodings of the blocks.}
    \label{table: dictionary data structure with block}
    \begin{ruledtabular}
        \begin{tabular}{cc}
            \textbf{Keys} & \textbf{Values} \\
            \hline
            0 & $\left\{(\beta_{0},i,j) :B_{ij}=\mathcal B_0, \beta_{0} = A_0, (i,j)\in\left(c_{0}(j),S_{c}(0)\right) \right\}$ \\
            1 & $\left\{(\beta_{1},i,j) :B_{ij}=\mathcal B_1, \beta_{1} = A_1, (i,j)\in\left(c_{1}(j),S_{c}(1)\right) \right\}$ \\
            2 & $\left\{(\beta_{2},i,j) :B_{ij}=\mathcal B_2, \beta_{2} = A_2, (i,j)\in\left(c_{2}(j),S_{c}(2)\right) \right\}$ \\
            \vdots & \vdots \\
        \end{tabular}
    \end{ruledtabular}
\end{table}

With the structure, we implement the encoding of $B=\Sigma_{i,j}\ket{i}\bra{j}\otimes B_{ij}$ in Theorem~\ref{theorem block-encoding with classification of blocks}.

\begin{theorem}\label{theorem block-encoding with classification of blocks}

Suppose that a block matrix $B=\Sigma_{i,j}\ket{i}\bra{j}\otimes B_{ij}$ is block-sparse, with a dictionary data structure with $s_0$ keys as stated in Table~\ref{table: dictionary data structure with block}. If there exists index oracle $O_2$ such that
    \begin{equation*}
        \begin{aligned}
        &O_2\ket{l}_{\mathrm{idx}}\ket{0}_{\mathrm{del}}\ket{j}\\
        = &\begin{cases}
        \ket{l}_{\mathrm{idx}}\ket{0}_{\mathrm{del}}\ket{c_l(j)},\\
        \qquad\text{if } l \in\left[0, s_0-1\right] \text{ and } j \in S_c(l),\\[5pt]
        \ket{l}_{\mathrm{idx}}\ket{1}_{\mathrm{del}}\ket{j},\\
        \qquad\text{if } l \in\left[s_0, 2^{w}-1\right] \text{ or } j \notin S_c(l),
        \end{cases}
        \end{aligned}
    \end{equation*}

    and two state preparation oracles $\operatorname{PREP}$, $\operatorname{UNPREP}$ such that
    \begin{equation*}
        \begin{split}
        &\operatorname{PREP}|0\rangle_{\mathrm{idx}}^{\otimes w}\\
        = &\frac{1}{\sqrt{\sum_{l=0}^{s_0-1}\left|A_l\right|}}\ \sum_{l=0}^{s_0-1} \sqrt{|A_l|}\ket{l}_{\mathrm{idx}}\\
         &+\frac{1}{\sqrt{\sum_{l=0}^{s_0-1}\left|A_l\right|}}\sum_{l=s_0}^{2^{w}-1} 0\ket{l}_{\mathrm{idx}},
        \end{split}
    \end{equation*}   
    \begin{equation*}
        \begin{split}
        &\operatorname{UNPREP}^{\dagger}|0\rangle_{\mathrm{idx}}^{\otimes w}\\
        = &\frac{1}{\sqrt{\sum_{l=0}^{s_0-1}\left|A_l\right|}}\ \sum_{l=0}^{s_0-1}\sqrt{|A_l|}\,e^{-\imath\varphi_l}|l\rangle_{\mathrm{idx}}\\
         &+\frac{1}{\sqrt{\sum_{l=0}^{s_0-1}\left|A_l\right|}}\sum_{l=s_0}^{2^{w}-1} 0|l\rangle_{\mathrm{idx}},
        \end{split}
    \end{equation*}
    then one can implement a $(\sum_{l=0}^{s_0-1}\left|A_l\right|, w+1+a, \sqrt{d_c d_r}\varepsilon)$-block-encoding of $B$ where $d_c$, $d_r$ are respectively the sparsity of the block-column and block-row, with one use of each of $U$, $\operatorname{PREP}$, $\operatorname{UNPREP}$, $O_2$.

\end{theorem}

\begin{proof}
    Observe that 
    \begin{equation*}
         \begin{split}
         \widetilde{U}
         ={}&(\operatorname{PREP}\otimes I_{1+r+a})(O_2\otimes I_{r+a})\\
          &\times(I_{t+1}\otimes U)(\operatorname{UNPREP}\otimes I_{1+r+a}),
         \end{split}
    \end{equation*}
    with $U$ as in \eqref{equation Ublockclass} is the desired encoding. Figure~\ref{figure: dictionary sparse block matrix block-encoding with block} shows the construction of block-encoding with the oracles mentioned in the theorem.

     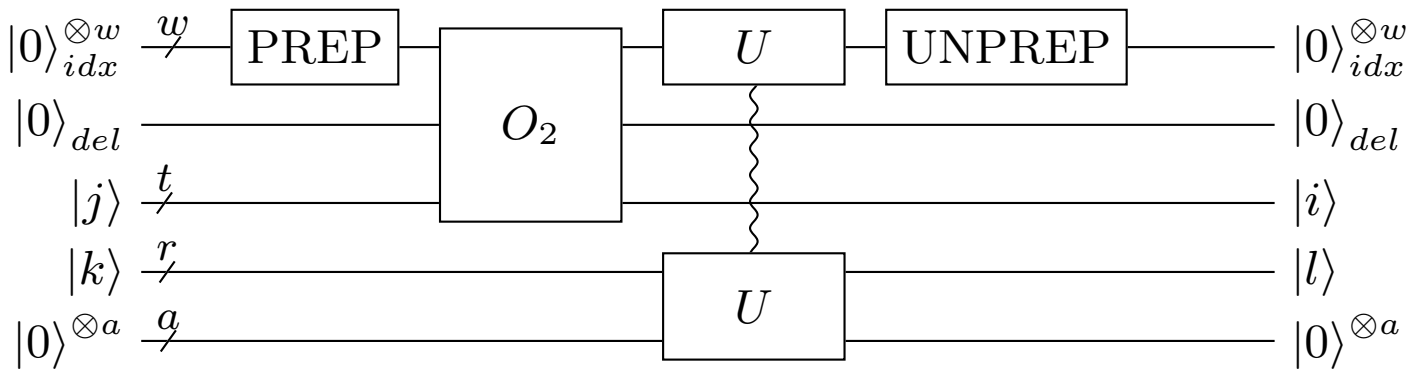
\begin{figure*}[htbp]
    \centering
    \begin{tikzpicture}
        \begin{yquant}
            qubit {$\ket{0}^{\otimes w}_{idx}$} idx;
            qubit {$\ket{0}_{del}$} del;
            qubit {$\ket{j}$} j;
            qubit {$\ket{k}$} k;
            qubit {$\ket{0}^{\otimes a}$} a;
            
            ["north:$w$" 
            {font=\protect\footnotesize, inner sep=0pt}]
            slash idx;
            ["north:$t$" 
            {font=\protect\footnotesize, inner sep=0pt}]
            slash j;
            ["north:$r$" 
            {font=\protect\footnotesize, inner sep=0pt}]
            slash k;
            ["north:$a$" 
            {font=\protect\footnotesize, inner sep=0pt}]
            slash a;
            
            hspace {5pt} -;
            box {$\operatorname{PREP}$} idx;
            hspace {5pt} -;
            [x radius=6mm] box {$O_2$} (idx,del,j) ;
            hspace {5pt} -;
            [x radius=6mm] box {$U$} (idx,k,a) ;
            hspace {5pt} -;
            box {$\operatorname{UNPREP}$} idx;
            hspace {5pt} -;
            output {$\ket{0}^{\otimes w}_{idx}$} idx;
            hspace {5pt} -;
            output {$\ket{i}$} j;
            hspace {5pt} -;
            output {$\ket{l}$} k;
            hspace {5pt} -;
            output {$\ket{0}^{\otimes a}$} a;
            hspace {5pt} -;
            output {$\ket{0}_{del}$} del;
            
        \end{yquant}
    \end{tikzpicture}
    \caption{Dictionary-based block-encoding of block-sparse matrix with classification by the encodings of the blocks.}
    \label{figure: dictionary sparse block matrix block-encoding with block}
    \end{figure*}

    Let $j$ be the block-column index and let $\ket{\psi_j}$ be any state of the system register. After $\operatorname{PREP}$ and $O_2$,
    \begin{equation*}
        \begin{split}
        &\ket{0}^{\otimes w}\ket{0}_{\mathrm{del}}\ket{j}\ket{\psi_j}\\
        \xr{\operatorname{PREP}} &\bar\alpha^{-1/2}\sum_{l=0}^{s_0-1}\sqrt{|A_l|}\,\ket{l}\ket{0}\ket{j}\ket{\psi_j}\\
        \xr{O_2} &\bar\alpha^{-1/2}\sum_{l:\,j\in S_c(l)}\!\!\sqrt{|A_l|}\ket{l}\ket{0}\ket{c_l(j)}\ket{\psi_j}\\
         &+\bar\alpha^{-1/2}\sum_{l:j\notin S_c(l)}\sqrt{|A_l|}\ket{l}\ket{1}\ket{j}\ket{\psi_j},
        \end{split}
    \end{equation*}
    with $\bar{\alpha}=\sum_{l=0}^{s_0-1}\left|A_l\right|$; the $a$ ancilla
    qubits remain in $\ket{0}$ throughout and are suppressed. The unitary $U$ of \eqref{equation Ublockclass} applies $U_l$ in
    the branch of key $l$ and leaves the key register unchanged. Applying $\operatorname{UNPREP}$, the overlap with $\bra{0}^{\otimes w}\bra{0}_{\mathrm{del}}\bra{i}_{\mathrm{row}}$ is
    \begin{equation*}
        \begin{split}
        &\bra{0}^{\otimes w}\bra{0}_{\mathrm{del}}\bra{i}\bra{0}^{\otimes a}\,\tilde U\,\ket{0}^{\otimes w}\ket{0}_{\mathrm{del}}\ket{j}_{\mathrm{col}}\ket{0}^{\otimes a}\\
        = &\frac{1}{\bar\alpha}\sum_{l=0}^{s_0-1}A_l\,\delta_{i,c_l(j)}\,\bra{0}U_l\ket{0}\\
        = &\frac{1}{\bar\alpha}\sum_{l=0}^{s_0-1}\delta_{i,c_l(j)}\,\mathcal B_l
        =\frac{B_{ij}}{\bar\alpha},
        \end{split}
    \end{equation*}
    The encoding error is bounded as in Theorem~\ref{theorem: block-encoding of block-sparse matrix with sub},
    \begin{equation*}
         \begin{split}
         &\left\|(\bra{0}^{\otimes w+1+a}\otimes I)\tilde U (\ket{0}^{\otimes w+1+a}\otimes I)-\frac{B}{\bar\alpha}\right\|\\
         \le &\frac{\sqrt{d_cd_r}}{\bar\alpha}\max_l A_l\,\varepsilon
         \le \sqrt{d_cd_r}\varepsilon ,
         \end{split}
     \end{equation*}
     where the last step uses $A_l\le\bar\alpha$.\end{proof}

These two theorems reduce each protocol to a handful of oracles and to the encoding of a single block; the next section implements these components.

\section{Implementation of the oracles}\label{section implementations}

The sparse Boolean memory is taken from Ref.~\cite{zhang2022quantum}, the state-preparation oracles from Ref.~\cite{mao2024toward}, and the oracle $O_2$ from Ref.~\cite{yang2025dictionary}; the multi-controlled gates follow Ref.~\cite{claudon2024polylogarithmic}. Section~\ref{subsection Oc implementation with sub} gives the implementation of the index oracles $O_{1,c}$ and $O_{1,r}$, and Section~\ref{subsection complexity of U} the diagonal-block encoding of a single block together with the controlled block-encoding $U$.

\subsection{Implementation of the index oracles $O_{1,c}$ and $O_{1,r}$}\label{subsection Oc implementation with sub}

In this subsection, we show the implementation of $O_{1,c}$ and $O_{1,r}$ with sparse Boolean memory (SBM). The oracle $O_2$ of the second protocol is the column oracle of the dictionary in~\cite{yang2025dictionary}, whose implementation is given there; we therefore do not repeat it here. Consider an $n_f$-index, $\tilde{n}$-word Boolean function
$f:\{0,1\}^{n_f} \rightarrow\{0,1\}^{\tilde{n}}$. Let $\mathcal{S}_f=\{k \mid f(k) \neq 0 \cdots 0\}$ containing all input indexes with non-zero output. The Boolean function $f$ is called $s_f$-sparse when $\mathcal{S}_f$ contains no more than $s_f$ non-zero elements. Its corresponding sparse Boolean function selector satisfies $\operatorname{select}(f)\ket{k}\ket{z}=\ket{k}\ket{z \oplus f(k)}$, where $\oplus$ represents bitwise XOR. Denote by $[f(k)]_l$ the $l$-th digit of $f(k)$; then $\operatorname{select}(f)$ can be represented as
\begin{equation}\label{equation select(f)}
    \begin{split}
    \operatorname{select}(f)\equiv &\sum_{k=0}^{2^{n_f}-1}\ket{k}\bra{k}\\
     &\otimes\bigotimes_{l=\tilde{n}}^1\left([f(k)]_l X+\overline{[f(k)]_l}I\right),
    \end{split}
\end{equation}
where $\overline{[f(k)]_l}$ is the NOT of $[f(k)]_l$, $X$ is the Pauli-$X$ operator and $I$ represents the single-qubit identity. 

The column-to-row (block-column) oracle $O_{1,c}$ can be implemented in three stages (here and below $s$ is the number of non-zero blocks):
\begin{itemize}
   \item Stage 1. Perform a Pauli-X on the $del_0$ register.
   \begin{equation*}
       \ket{0}_{\mathrm{del_0}} \xrightarrow{X}\ket{1}_{\mathrm{del_0}} .
   \end{equation*}
  
   \item Stage 2. Perform a ranging SBM $O_{1,c}^{(1)}$.

   We introduce a $(w+t)$-index, $1$-word, $s_{c_1}$-sparse Boolean function $f_{c_1}(l, j):\{0,1\}^{w+t} \mapsto \{0,1\}$ defined as 
   \begin{equation*}
       f_{c_1}(l, j)= 
       \begin{cases}1, & \text { if } l \in\left[0, s_0-1\right] \text { and } j \in S_c(l), \\ 
       0, & \text { if } l \in\left[s_0, 2^{w}-1\right] \text { or } j \notin S_c(l) .\end{cases}
   \end{equation*}
   The sparsity of $f_{c_1}$ is given by 
   \begin{equation*}
       \begin{split}
       s_{\mathrm{c}_1}= &\left|\left\{(l, j): f_{\mathrm{c}_1}(l, j) \neq 0\right\}\right|\\
       = &\left|\left\{(l, j): l \in\left[0, s_0-1\right] \text{ and } j \in S_c(l)\right\}\right|=s,
       \end{split}
   \end{equation*}
   where the last equality holds, as the number of non-zero indices of the non-zero blocks $(l, j)$ is equal to the count of non-zero blocks in the matrix. Therefore, there exists an SBM $O_{1,c}^{(1)}$ such that
   \begin{equation*}
       \begin{split}
       O_{1,c}^{(1)}= &\operatorname{select}\left(f_{\mathrm{c}_1}\right)\\
       = &\sum_{l, j=0}^{2^{w}-1,2^t-1}\ket{l}\bra{l}_{\mathrm{idx}}\\
        &\otimes\left(f_{\mathrm{c}_1}(l, j) X+\overline{f_{\mathrm{c}_1}(l, j)} I\right)_{\mathrm{del_0}} \otimes \ket{j}\bra{j}.
       \end{split}
   \end{equation*}
   The $\ket{j}\bra{j}$ acts on the second t-qubit register in Figure~\ref{figure: dictionary sparse block matrix block-encoding with sub}. When $(l, j)$ corresponds to a triplet in the dictionary data structure in Table~\ref{table: dictionary data structure c_l (j),S_c(l) with sub}, $O_{1,c}^{(1)}$ changes the $\ket{1}$ in the $del_0$ register into $\ket{0}$.
  
   \item Stage 3.

   We introduce a $(w+t+1)$-index, $t$-word, $s_{c_2}$-sparse Boolean function $f_{c_2}(l, j, \mathrm{del}_0):\{0,1\}^{w+t+1} \mapsto \{0,1\}^t$ as
   \begin{equation*}
       f_{c_2}(l, j, \mathrm{del_0})= 
       \begin{cases}c_l(j), & \text { if } \mathrm{del_0}=0 
       \\ 0, & \text { if } \mathrm{del_0}=1\end{cases}
   \end{equation*}
   where $s_{c_2}=\left|\left\{(l, j): f_{c_2}(l, j) \neq 0\right\}\right|=s$. There exists a SBM $O_{1,c}^{(2)}$ such that
   \begin{equation*}
        \begin{aligned}
        O_{1,c}^{(2)}= &\operatorname{select}\left(f_{\mathrm{c}_2}\right)\\
        = &\sum_{l=0, j=0}^{2^{w}-1,2^t-1}\ket{l}\bra{l}_{\mathrm{idx}} \otimes\ket{0}\bra{0}_{\mathrm{del_0}}\\
         &\otimes \bigotimes_{k=0}^{t-1}\left(\left[f_{\mathrm{c}_2}(l, j, 0)\right]_k X+\overline{\left[f_{\mathrm{c}_2}(l, j, 0)\right]_k} I\right) \otimes \ket{j}\bra{j}\\
         &+\sum_{l=0, j=0}^{2^{w}-1,2^t-1}\ket{l}\bra{l}_{\mathrm{idx}} \otimes \ket{1}\bra{1}_{\mathrm{del_0}}\\
         &\otimes \bigotimes_{k=0}^{t-1}\left(\left[f_{\mathrm{c}_2}(l, j, 1)\right]_k X+\overline{\left[f_{\mathrm{c}_2}(l, j, 1)\right]}_k I \right) \otimes \ket{j}\bra{j}.
        \end{aligned}
   \end{equation*}
\end{itemize}

The total oracle $O_{1,c}$ can be represented by
\begin{equation*}
    O_{\mathrm{c}}= O_{1,c}^{(2)} O_{1,c}^{(1)} X.
\end{equation*}

Here $O_{1,c}^{(1)} X$ prepares the state $\ket{0}$ in the $\mathrm{del}_0$ register when $l \in\left[0, s_0-1\right]$ and $j \in S_c(l)$, and $O_{1,c}^{(2)}$ prepares the state $\ket{c_l(j)}$ in the first t-qubit register when $l \in\left[0, s_0-1\right]$, $j \in S_c(l)$ and the state in the $\mathrm{del}_0$ register is $\ket{0}$. The function of $O_{1,c}$ can be seen as the following process,
\begin{equation*}
    \begin{split}
    &\ket{l}_{\mathrm{idx}}\ket{0}_{\mathrm{del_0}}\ket{0}^{\otimes t} \ket{j}\\
    \xrightarrow{O_{\mathrm{c}}} &\begin{cases}
    \ket{l}_{\mathrm{idx}}\ket{0}_{\mathrm{del_0}}\ket{c_l(j)}\ket{j},\\
    \qquad\text{if } l \in\left[0, s_0-1\right] \text{ and } j \in S_c(l),\\[4pt]
    \ket{l}_{\mathrm{idx}}\ket{1}_{\mathrm{del_0}}\ket{0}^{\otimes t}\ket{j},\\
    \qquad\text{if } l \in\left[s_0, 2^{w}-1\right] \text{ or } j \notin S_c(l),
    \end{cases}
    \end{split}
\end{equation*}

The implementation of $O_{1,r}$ is completely analogous and can be obtained by applying the same procedure; we therefore omit the details.

\subsection{The controlled block-encoding $U$}\label{subsection complexity of U}

The index oracles are now available; it remains to encode a single block $B_{ij}$ and to combine these encodings into the controlled operator $U$. Both protocols implement $U$ in the same way, and differ only in their control registers, which are the block-row and block-column registers ($2t$ qubits) in the first protocol and the key register ($w$ qubits) in the second. On diagonal blocks the multiplexed rotation that implements $U$ is controlled in addition on the $r$ intra-block qubits, i.e. on $n+t$ qubits in the first protocol and $w+r$ in the second. 

For the Hamiltonians of interest, moreover, every block is diagonal, so the encoding of a single block, and hence of the controlled operator $U$, is implemented as follows.

Suppose that every block $B_{ij}$ of the block-sparse matrix $B = \sum_{i,j} \ket{i}\bra{j}\otimes B_{ij}$ is a diagonal matrix of size $2^r \times 2^r$, i.e.
$$B_{ij} = \operatorname{diag}\bigl(b_{ij,0}, b_{ij,1},\dots,b_{ij,2^r-1}\bigr),\qquad b_{ij,k}\in\mathbb C .$$
For such a diagonal block, the optimal encoding of the block can be constructed with a single ancilla qubit and a uniformly controlled single-qubit rotation. Indeed, for a general complex diagonal matrix $D=\operatorname{diag}(d_0,\dots,d_{2^r-1})$, let
$$\gamma = \|D\| = \max_{0\le k<2^r} |d_k|,\qquad \rho_k = \frac{|d_k|}{\gamma},\qquad \theta_k = \arg d_k .$$
For each $k$ define the single-qubit unitary ($\imath$ is the imaginary unit)
$$R_k =
\begin{pmatrix}
\rho_k e^{\imath\theta_k} & -\sqrt{1-\rho_k^2}\, e^{\imath\theta_k}\\[4pt]
\sqrt{1-\rho_k^2}\, e^{-\imath\theta_k} & \rho_k e^{-\imath\theta_k}
\end{pmatrix}
\in U(2),$$
which satisfies $\langle 0|R_k|0\rangle = d_k/\gamma$. Then the operator
$$U_D = \sum_{k=0}^{2^r-1} |k\rangle\langle k|\otimes R_k$$
is a $\gamma$-block-encoding of $D$, i.e.
$$\langle 0|_a U_D |0\rangle_a = \frac{D}{\gamma}.$$
The normalization factor $\gamma=\|D\|$ attains the spectral-norm lower bound $\gamma\ge\|D\|$ required for any block-encoding; hence this construction is optimal.
Applying this to each diagonal block $B_{ij}$, we obtain an encoding $U_{ij}$ of the block with subnormalization
$$\beta_{ij} = \|B_{ij}\| = \max_{0\le k<2^r} |b_{ij,k}|,$$
using only one auxiliary qubit. The corresponding unitary is
$$U_{ij} = \sum_{k=0}^{2^r-1} \ket{k}\bra{k}\otimes R_{ij,k},$$
where $R_{ij,k}$ is constructed from $b_{ij,k}$ exactly as above. The controlled block-encoding takes the form
$$U=\sum_{i,j}\ket{i}\bra{i}\otimes\ket{j}\bra{j}\otimes U_{ij}$$
in the first protocol, where each rotation $R_{ij,k}$ is controlled on $2t+r=n+t$ qubits, and
$$U=\sum_{l=0}^{s_0-1}\ket{l}\bra{l}_{\mathrm{idx}}\otimes I_{1+t}\otimes U_l$$
in the second, with $U_l=\sum_{k=0}^{2^r-1}\ket{k}\bra{k}\otimes R_{l,k}$, where each rotation $R_{l,k}$ is controlled on $w+r$ qubits. Consequently, $U$ acts as a multiplexed single-qubit rotation on one ancilla qubit; its implementation applies the at most $s\,s'$ distinct rotations of the first protocol (and at most $s_0s'$ of the second) successively, so their depths add, where $s$ is the number of non-zero blocks and $s'$ is the maximum number of non-zero diagonal entries of a block. Since a multi-controlled NOT gate with $N$ controls has depth $\Theta(\log^3 N)$ and size $\mathcal{O}(N\log^4 N)$~\cite{claudon2024polylogarithmic}, and a multi-controlled unitary decomposes into three single-qubit gates and two multi-controlled NOT gates, the rotations of the first protocol have depth $\Theta(\log^3(n+t))$ and size $\mathcal{O}((n+t)\log^4(n+t))$, and those of the second have depth $\Theta(\log^3(w+r))$ and size $\mathcal{O}((w+r)\log^4(w+r))$. These constructions complete the implementation; their cost is analysed in the next section.

\section{Complexity of the block-encoding protocols}\label{section complexity with sub}

This section analyses the size and depth of the two protocols. Section~\ref{subsection complexity of Oc and Or} derives the cost of the block-encoding with the diagonal-block encoding of the blocks, and Section~\ref{subsection complexity-blockclass} gives the cost of the second protocol. The multi-controlled gates in the controlled block-encoding $U$ are implemented with the multi-controlled NOT construction of Ref.~\cite{claudon2024polylogarithmic}, whose depth is $\Theta(\log^3 N)$ and size $\mathcal{O}(N\log^4 N)$ for $N$ controls. 

\subsection{Complexity of the first protocol}\label{subsection complexity of Oc and Or}

We begin with the index oracles.
\begin{lemma}[Depth complexity of SBM \cite{zhang2022quantum}]\label{lemma depth of SBM}
    Given an $n_f$-index, $\tilde{n}$-word, $s_f$-sparse Boolean function f, $\operatorname{select}(f)$ in Eq.~\eqref{equation select(f)} can be realized with a quantum circuit with circuit depth $O(\log (n_f s_f \tilde{n}))$ and $O(n_f s_f \tilde{n})$ ancilla qubits with single- and two-qubit gates.
\end{lemma}
The size complexity is left open in Ref.~\cite{zhang2022quantum}; we close this gap in Lemma~\ref{lemma size of SBM}, whose proof is given in Appendix~\ref{section prove size of SBM}.
\begin{lemma}[Size complexity of SBM]\label{lemma size of SBM}
    Given an $n_f$-index, $\tilde{n}$-word, $s_f$-sparse Boolean function f, $\operatorname{select}(f)$ in Eq.~\eqref{equation select(f)} can be realized with a quantum circuit with circuit size $O(\tilde{n}s_fn_f)$ with single- and two-qubit gates.
\end{lemma}
From the two lemmas above, we obtain the size and depth complexities of the two index oracles. 
\begin{lemma}[Complexity of $O_{1,c}$ and $O_{1,r}$]\label{theorem size of O_c}
    Let $B=\Sigma_{i,j}\ket{i}\bra{j}\otimes B_{ij}$,  where $i,j\in {0,1,\dots,2^t-1}$. The index oracles $O_{1,c}$ and $O_{1,r}$ can be implemented by SBM with depth $O(\log (st(w+t)))$ and size $O(st(w+t))$, where $s$ is the number of non-zero blocks.
\end{lemma}
\begin{proof}
    In stage 1, there is only an X gate with depth $1$ and size $1$. 
    
    In stage 2, ranging SBM $O_{1,c}^{(1)}$ corresponds to a $(w+t)$-index, $1$-word, $s_{c_1}$-sparse Boolean function $f_{c_1}(l, j)$, with $s_{c_1}=s$. So, the depth and size of $O_{1,c}^{(1)}$ are $O(\log(s(w+t)))$ and $O(s(w+t))$ respectively. 
    
    In stage 3, $O_{1,c}^{(2)}$ SBM corresponds to a $(w+t+1)$-index, $t$-word, $s_{c_2}$-sparse Boolean function $f_{c_2}(l, j, \mathrm{del_0})$. So, the depth and size of $O_{1,c}^{(2)}$ are $O(\log(st(w+t+1)))$ and $O(st(w+t+1))$ respectively.

    Therefore, the total depth and size of $O_{1,c}$ are $O(\log (st(w+t)))$ and $O(st(w+t))$.

    Since $O_{1,r}$ is constructed by exactly the same procedure as $O_{1,c}$ and differs from it only in that $S_c(l)$ and $c_l$ are replaced by $S_r(m)$ and $r_m$, the two oracles have identical circuit structure and hence share the size and depth bounds stated above.
\end{proof}

Every block $B_{ij}$ is diagonal and is encoded at its spectral norm, $\beta_{ij}=\|B_{ij}\|$, by the construction of Section~\ref{subsection complexity of U}. The multiplexed rotation that implements the resulting controlled operator $U$ has $n+t$ control qubits; its cost is stated in Lemma~\ref{theorem size of U}.

\begin{lemma}[Complexity of $U$]\label{theorem size of U}
    Suppose every $B_{ij}$ is diagonal and encoded by the diagonal-block encoding of Section~\ref{subsection complexity of U}, so that the multiplexed rotation implementing $U=\Sigma_{i,j}\ket{i}\bra{i}\otimes\ket{j}\bra{j}\otimes U_{ij}$ has $(n+t)$-qubit control. Then $U$ can be implemented with circuit depth $\Theta(ss^{\prime}\log^3(n+t))$ and size $\mathcal{O}(ss^{\prime}(n+t)\log^4(n+t))$. Here $s$ is the number of non-zero blocks and $s^{\prime}$ is the largest number of non-zero diagonal entries of a block.
\end{lemma}

\label{subsection complexity of diagonal block with sub}
Combining these bounds for the individual operators, we obtain the total cost of the first protocol. The index oracles $O_{1,c}$ and $O_{1,r}$ cost depth $O(\log(st(w+t)))$ and size $O(st(w+t))$; the $2t$-qubit SWAP gate costs depth $O(1)$ and size $O(t)$; and $\operatorname{PREP}$ and $\operatorname{UNPREP}$ are no more expensive than $U$. The total is therefore the $U$ cost together with these oracle terms, as stated in Theorem~\ref{theorem size of whole}.

\begin{theorem}[Complexity of the block-encoding of a block matrix with diagonal blocks]\label{theorem size of whole}
    Let $2^n\times2^n$ matrix $B=\Sigma_{i,j}\ket{i}\bra{j}\otimes B_{ij}$, where $i,j\in \{0,1,\dots,2^t-1\}$, every $B_{ij}$ is a $2^r\times2^r$ diagonal matrix and $n=r+t$. $s$ is the number of non-zero blocks and $s^{\prime}$ is the largest number of non-zero diagonal entries of a block. Every $B_{ij}$ is encoded at its spectral norm, $\beta_{ij}=\|B_{ij}\|$. The total depth and size complexity of the block-encoding of the block matrix $B$ with classification by subnormalizations are $\mathcal{O}\big(ss^{\prime}\log^3(n+t)+\log(st(w+t))\big)$ and $\mathcal{O}\big(ss^{\prime}(n+t)\log^4(n+t)+st(w+t)\big)$, respectively.
\end{theorem}

\subsection{Complexity of the second protocol}\label{subsection complexity-blockclass}

Having analysed the first protocol, we repeat the analysis for the second, with the dictionary of Section~\ref{section blockencoding with encoding of each block} and with every block diagonal and encoded at its spectral norm as in Section~\ref{subsection complexity of diagonal block with sub}.

Recall that $s_0$ is the number of keys and $w=\lceil\log s_0\rceil$ is the width of the key register, $s$ is the number of non-zero blocks, $s'$ is the largest number of non-zero diagonal entries of a block, and $r+t=n$. 

The complexity of $O_2$ follows from the next lemma.
\begin{lemma}\label{lemma size of O_2}
    Given a $2^t\times2^t$ matrix with $s$ non-zero entries (the block pattern), the column oracle $O_2$ in \cite{yang2025dictionary} can be implemented with circuit depth $O(\log(st(w+t)))$ and circuit size $O(st(w+t))$ by single- and two-qubit gates.
\end{lemma}
The implementation of $O_2$ in Ref.~\cite{yang2025dictionary} is divided into five stages, three of which are sparse Boolean memories of index width $w+t$ or $w+t+1$, word length at most $t$, and sparsity $s$; the other two are a Pauli-$X$ gate and a controlled $2t$-qubit SWAP gate. Applying Lemmas~\ref{lemma depth of SBM} and~\ref{lemma size of SBM} to these stages gives $O_2$ circuit depth $O(\log(st(w+t)))$ and circuit size $O(st(w+t))$, the same depth as that obtained in Ref.~\cite{yang2025dictionary} with $n=t$. These are the last terms of Theorem~\ref{theorem complexity of block-encoding with classification of blocks}. The rotations are indexed by a key and a diagonal entry, so there are at most $s_0s^{\prime}$ of them, and each is controlled on the key register and the intra-block register, i.e. on $w+r$ qubits; this gives the first terms of the same theorem.

\begin{theorem}[Complexity of the block-encoding with classification by the encodings of the blocks]\label{theorem complexity of block-encoding with classification of blocks}
    Let $2^n\times2^n$ matrix $B=\Sigma_{i,j}\ket{i}\bra{j}\otimes B_{ij}$, where $i,j\in \{0,1,\dots,2^t-1\}$, every $B_{ij}$ is a $2^r\times2^r$ diagonal matrix and $n=r+t$. $s$ is the number of non-zero blocks and $s^{\prime}$ is the largest number of non-zero diagonal entries of a block. Every $B_{ij}$ is encoded at its spectral norm, $\beta_{ij}=\|B_{ij}\|$. The total depth and size complexity of the block-encoding of the block matrix $B$ with classification by the encodings of the blocks are $\mathcal{O}\big(s_0s^{\prime}\log^3(w+r)+\log(st(w+t))\big)$ and $\mathcal{O}\big(s_0s^{\prime}(w+r)\log^4(w+r)+st(w+t)\big)$, respectively.
\end{theorem}

We do not give a like-for-like table with other block-encoding protocols, since the bounds depend on the combination of encodings chosen for the block structure at hand (see Section~\ref{section conclusion}). These constructions are verified numerically in Section~\ref{section application}.

\section{Application and Numerical Test}
\label{section application}

In this section, we verify the correctness of the proposed dictionary-based block-encoding protocols in the framework of Schr\"odingerization \cite{jin2024quantum} on the wave equation for acoustic pressure and Laplace's tidal equation: the tests check that the encoded operator reproduces the Schr\"odingerized Hamiltonian, rather than comparing the solution of the PDE with a classical solver. The two equations and their discretizations are summarized in Appendix~\ref{section quantum algorithm of acoustic equation and laplace tide equation}. We implement the full block-encoding circuits with Qiskit (\url{https://github.com/syh123456-sys/Dictionary-base-Block-encoding-for-block-matrices}) for numerical simulation. All simulation codes were written with DeepSeek V4.1 flash. The detailed numerical settings and the resource counts of the runs in this section are available in this repository, together with the scripts that reproduce them. Throughout this section, $\tau$ denotes time and $t$ the width of the block index.

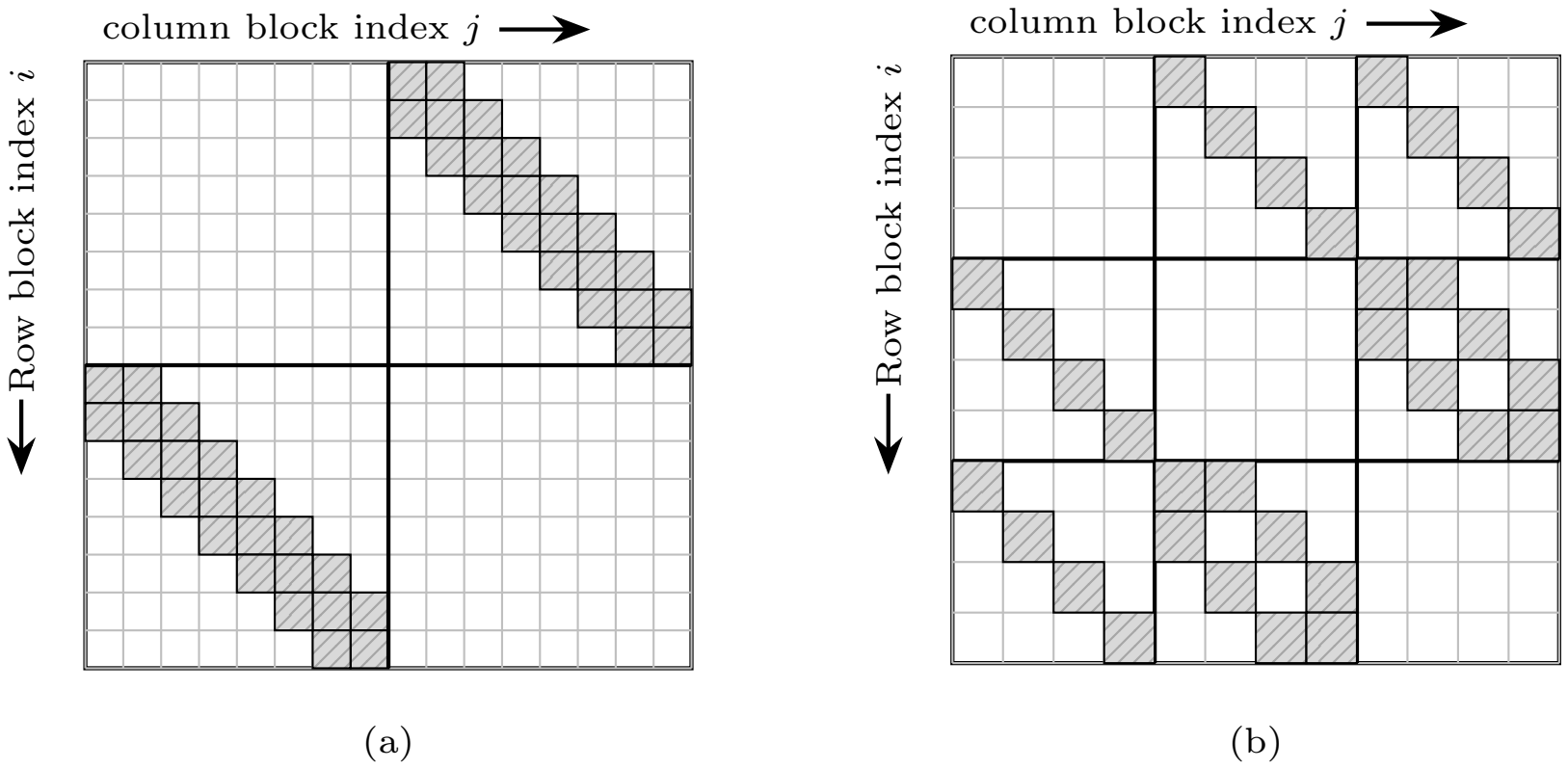
\begin{figure*}[!ht]
\centering
\begin{tikzpicture}[scale=0.26, every node/.style={font=\scriptsize}]
  \draw[thick] (0,0) rectangle (16,16);
  \foreach \x in {0,1,...,16} {
    \draw[gray!50, thin] (\x,0) -- (\x,16);
    \draw[gray!50, thin] (0,\x) -- (16,\x);
  }
  \foreach \i/\j in {1/8, 2/9, 3/10, 4/11, 5/12, 6/13, 7/14,
                     0/8, 1/9, 2/10, 3/11, 4/12, 5/13, 6/14, 7/15,
                     0/9, 1/10, 2/11, 3/12, 4/13, 5/14, 6/15,
                     8/1, 9/2, 10/3, 11/4, 12/5, 13/6, 14/7,
                     8/0, 9/1, 10/2, 11/3, 12/4, 13/5, 14/6, 15/7,
                     9/0, 10/1, 11/2, 12/3, 13/4, 14/5, 15/6} {
    \fill[gray!30] (\j,15-\i) rectangle +(1,1);
    \draw[pattern=north east lines, pattern color=gray!70] (\j,15-\i) rectangle +(1,1);
  }
  \draw[thick] (8,0) -- (8,16);
  \draw[thick] (0,8) -- (16,8);
  \node[above, anchor=south west] (cl) at (0,16) {column block index $j$};
  \draw[-{Stealth[length=2.6mm]}, thick] (cl.east) -- ++(2.4,0);
  \node[left, anchor=north east, inner sep=1pt] (rl) at (-1.2,16) {\rotatebox{90}{Row block index $i$}};
  \draw[-{Stealth[length=2.6mm]}, thick] (rl.south) -- ++(0,-2.0);
  \node at (8,-2.0) {(a)};
\end{tikzpicture}
\hspace{1.0cm}
\begin{tikzpicture}[scale=0.347, every node/.style={font=\scriptsize}]
  \draw[thick] (0,0) rectangle (12,12);
  \foreach \x in {0,1,...,12} {
    \draw[gray!50, thin] (\x,0) -- (\x,12);
    \draw[gray!50, thin] (0,\x) -- (12,\x);
  }
  \draw[thick] (4,0) -- (4,12);
  \draw[thick] (8,0) -- (8,12);
  \draw[thick] (0,4) -- (12,4);
  \draw[thick] (0,8) -- (12,8);
  \foreach \i/\j in {0/4, 0/8, 1/5, 1/9, 2/6, 2/10, 3/7, 3/11,
                     4/0, 4/8, 4/9, 5/1, 5/8, 5/10, 6/2, 6/9, 6/11, 7/3, 7/10, 7/11,
                     8/0, 8/4, 8/5, 9/1, 9/4, 9/6, 10/2, 10/5, 10/7, 11/3, 11/6, 11/7} {
    \fill[gray!30] (\j,11-\i) rectangle +(1,1);
    \draw[pattern=north east lines, pattern color=gray!70] (\j,11-\i) rectangle +(1,1);
  }
  \node[above, anchor=south west] (cl) at (0,12) {column block index $j$};
  \draw[-{Stealth[length=2.6mm]}, thick] (cl.east) -- ++(2.0,0);
  \node[left, anchor=north east, inner sep=1pt] (rl) at (-0.9,12) {\rotatebox{90}{Row block index $i$}};
  \draw[-{Stealth[length=2.6mm]}, thick] (rl.south) -- ++(0,-1.6);
  \node at (6,-1.6) {(b)};
\end{tikzpicture}
\caption{Block structure of the Schr\"odingerized Hamiltonians
$\hat H=H_1\otimes D_\mu-H_2\otimes I$ of (a) the one-dimensional wave
equation for acoustic pressure ($N_x=8$, $N_\xi=16$) and (b) Laplace's tidal equation
($N_\theta=4$, $N_\lambda=16$, $N_\xi=4$, one zonal wavenumber).  Grey blocks are non-zero, each of them a diagonal $N_\xi\times N_\xi$ matrix (for (b), at the retained zonal wavenumber), and blank blocks vanish.  In (a)
the $2N_x\times2N_x=16\times16$ block grid contains $s=44$ non-zero blocks; in (b)
the $3N_\theta\times3N_\theta=12\times12$ grid, split into the three field
sectors $u,v,\eta$ of $N_\theta=4$ latitudes each, contains $s=32$ non-zero
blocks (each of the $3N_\theta=12$ block positions per side is padded to $2^t=16$ in the encoding).\label{figure H_structure section5}}
\end{figure*}

Figure~\ref{figure H_structure section5} displays the block structure of the Schr\"odingerized Hamiltonians $\hat H=H_1\otimes D_\mu-H_2\otimes I$ that the following subsections encode.

\subsection{The wave equation for acoustic pressure}

The numerical tests are carried out for the one-dimensional case of Eq.~\eqref{equation standard form of wave equation p prime}, 
\begin{equation}\label{equation wave eqaution p}
     \frac{\partial^2 p}{\partial x^2}-\frac{1}{c^2}\frac{\partial^2 p}{\partial \tau^2}=0,    
\end{equation} 
on $[0,L_x]$ with $L_x=1$ and $c=1$, discretized in space by central finite differences on $N_x$ equally spaced nodes with mesh size $h_x=L_x/(N_x-1)$ (the two boundary rows of the resulting second-difference matrix are replaced by one-sided stencils). As in Appendix~\ref{subsection shrodingerisation}, we (i) write the equation in the first-order form Eq.~\eqref{equation generalPDE} with $\mathbf{u}=(p,\partial_\tau p)^{\mathrm{T}}$ and 
\begin{equation*}
    A=\left(\begin{matrix}0&I\\ L_d&0\end{matrix}\right),
\end{equation*}
where $L_d$ is the discrete second-derivative matrix; (ii) split $A$ into the Hermitian and anti-Hermitian parts $H_1=(A+A^{\dagger})/2$ and $H_2=(A-A^{\dagger})/(2\imath)$; and (iii) apply the warped phase transformation $\mathbf{w}(\tau,\xi)=e^{-\xi}\mathbf{u}(\tau)$ followed by the Fourier spectral discretization of the $\xi$-direction, with $N_\xi$ modes $\mu_k=(k-N_\xi/2)/L$ and $L=1$. The resulting Schr\"odinger-like equation Eq.~\eqref{equation final shordinger-like equation} has the Hermitian Hamiltonian, $\hat H=H_1\otimes D_\mu-H_2\otimes I$, where $D_\mu=\mathrm{diag}(\mu_0,\dots,\mu_{N_\xi-1})$. The two test cases choose grid sizes that are powers of two, $(N_x,N_\xi)=(2^2,2^3)$ and $(2^3,2^4)$ ($n=r+t$), so that $2^{t}=2N_x$ block positions and $2^{r}=N_\xi$ entries per block match the register widths of the circuit; for $(N_x,N_\xi)=(2^2,2^3)$ the corresponding dictionaries contain $s_0=4$ keys for the first protocol and $s_0=8$ keys for the second, and for $(2^3,2^4)$ they contain $s_0=4$ and $s_0=8$ keys; the widths are $w=2$ and $w=3$ index qubits.

\subsection{Laplace's tidal equation}

The numerical tests are carried out for Eq.~\eqref{equation tidal} on
$\lambda\in[0,2\pi)$, $\theta\in(-\pi/2,\pi/2)$, discretized in space by central finite
differences. The longitude is divided into $N_\lambda$ equally spaced nodes
$\lambda_m=mh_\lambda$, $h_\lambda=2\pi/N_\lambda$, $m=0,\dots,N_\lambda-1$, with the periodic
identification $\chi_{N_\lambda}=\chi_0$, so that the central stencil never leaves the interval; the
latitude is divided into $N_\theta$ equally spaced nodes
$\theta_n=-\pi/2+(n+\tfrac12)h_\theta$, $h_\theta=\pi/N_\theta$, $n=0,\dots,N_\theta-1$,
staggered by half a mesh so that no node sits at the poles, where the coefficients
$1/\cos\theta$ of \eqref{equation tidal} are singular. Both derivatives are approximated by the
three-point central differences
\begin{equation}
(D_\lambda \chi)_m=\frac{\chi_{m+1}-\chi_{m-1}}{2h_\lambda},\qquad
(D_\theta \chi)_n=\frac{\chi_{n+1}-\chi_{n-1}}{2h_\theta},
\label{eq:centraltide}
\end{equation}
the divergence term of the continuity equation being discretized by the same stencil applied to
the product, $\bigl(D_\theta(\cos\theta\,v)\bigr)_n=\bigl(\cos\theta_{n+1}v_{n+1}
-\cos\theta_{n-1}v_{n-1}\bigr)/(2h_\theta)$; the two rows adjacent to the poles, where the
central stencil is not available, are replaced by one-sided differences. Ordering the unknowns
by field and then by latitude node, $\mathbf{u}=(u,v,\eta)^{\mathrm T}$ and writing
$F_\theta=\operatorname{diag}(f_n)$, $S_\theta=\operatorname{diag}(\sec\theta_n)$,
$C_\theta=\operatorname{diag}(\cos\theta_n)$, the discretized operator is the
$3\times3$ block matrix
\begin{equation*}A_N=
\begin{bmatrix}
0 & F_\theta & -\frac{1}{R} S_\theta D_\lambda\\[4pt]
-F_\theta & 0 & -\frac{1}{R} D_\theta\\[4pt]
-\frac{gH}{R} S_\theta D_\lambda & -\frac{gH}{R} S_\theta D_\theta C_\theta & 0
\end{bmatrix},
\end{equation*}
where $D_\lambda$ is the circulant and $D_\theta$ the tridiagonal matrix of \eqref{eq:centraltide}, and the diagonal matrices act on the latitude register; thus, before the Fourier reduction below, each entry is a tensor product of an operator on the $N_\lambda$ longitude nodes and one on the $N_\theta$ latitude nodes, so that $A_N$ inherits the $3\times3$ block structure of \eqref{eq:tideA}. Since the longitude is periodic, we Fourier analyse it and retain a single zonal wavenumber $k=1$, so that $D_\lambda\to\imath\kappa$ with $\kappa=\sin(2\pi k/N_\lambda)/h_\lambda$; the longitude nodes then do not enter the register widths, and $A_N$ reduces to a $3N_\theta\times3N_\theta$ matrix acting on the latitude register. The test case chooses $N_\lambda$, $N_\theta$, $N_\xi$ as powers of two, so that $2^t\ge3N_\theta$ block positions and $2^r=N_\xi$ entries per block match the register widths of the circuit. We take $N_\theta = 4$, $N_\lambda = 16$, $N_\xi = 4$ in our code; the corresponding dictionary contains $s_0=8$ keys for the first protocol and $s_0=24$ for the second, i.e. $w=3$ and $w=5$ index qubits, respectively.

In summary, the numerical results confirm the correctness of the dictionary-based block-encodings: in every case the encoded operator reproduces the Schr\"odingerized Hamiltonian, every block is encoded at its spectral norm, and the total subnormalization is $\bar\alpha=\sum_l|A_l|$, while the number of keys, index qubits and state-preparation amplitudes is set by the number of distinct block norms together with the refinement into partial permutations, rather than by the number of non-zero blocks. These properties are particularly beneficial for PDE-derived Hamiltonians such as the wave equation for acoustic pressure and Laplace's tidal equation, where the block-sparse, diagonal-block structure is generic. These results lead to the outlook below.

\vspace*{10pt}
\section{Conclusion and Outlook}\label{section conclusion}

We have introduced two dictionary-based block-encoding protocols for block-sparse matrices $B=\sum_{i,j}\ket{i}\bra{j}\otimes B_{ij}$, which classify the non-zero blocks by their subnormalizations or by the encodings of the blocks. In the first protocol, blocks sharing a subnormalization form a common key whose entries form a partial permutation of the block indices (Section~\ref{section blockencoding with sub}), so that the block row is a function of the block column and can be computed rather than sampled; the resulting block-encoding has subnormalization $\sum_l|A_l|$ and is assembled from two index oracles, state preparation, and a controlled block-encoding $U$ whose control qubits lie in the block-row, block-column and intra-block registers (Theorem~\ref{theorem: block-encoding of block-sparse matrix with sub}). In the second protocol, a key collects blocks that are equal as matrices, so that one encoding $U_l$ serves every block of the key and the controlled encoding is controlled on the key register alone; the size and depth then depend on the number of keys and the block size rather than directly on the dimension (Theorem~\ref{theorem block-encoding with classification of blocks}). For diagonal blocks both protocols admit closed-form costs, and the numerical tests on the Schr\"odingerized wave equation for acoustic pressure and on Laplace's tidal equation confirm the predicted subnormalization and the correctness of the encodings.

Several directions remain open. The closed-form costs are derived here for diagonal blocks, where every block is encoded exactly at its spectral norm; extending the analysis to blocks with a general sparse structure would widen the class of discretized equations that the protocols cover as well as a range of engineering problems that generate repeated blocks. The gain observed in the numerical tests rests on two structural properties---diagonal blocks that are fully populated, and few distinct block norms---that the Schr\"odingerized wave equation for acoustic pressure happens to satisfy; identifying other families of matrices with the same properties, for instance the discretizations of higher-dimensional or variable-coefficient equations, and testing them at larger scale, is the natural next step. Combining the results of this paper with other element-wise block-encodings, or directly studying how different combinations of block-encodings perform on specific problems, is also an interesting and open question. Our block encoding is a flexible architecture: the block structure and the sub-blocks can be matched by a more suitable combination of encodings determined by the analysis of the specific problem, so the complexity retains a degree of case dependence and a single comparison would be of limited value. For this reason, we have not compared the complexity with that of previous block-encoding protocols.

\begin{acknowledgments}
The authors are grateful to the members of their research group for many
helpful discussions, and to the School of Mathematical Sciences, Harbin
Engineering University, for its support. This work was supported by the Fundamental Research Funds for the Central Universities (Grant No.~3072024XX2401) and by the project ``Efficient solution of Laplace tidal equation and its application in Longjiang extreme weather warning'' (Grant No.~3072026LJ2401). Finally, the authors acknowledge the use
of Qiskit for the numerical simulations and the assistance of DeepSeek V4.1 flash.
\end{acknowledgments}

\bibliography{references} 

\appendix
\section{Size complexity of SBM}\label{section prove size of SBM}

In this section, we give a proof of lemma~\ref{lemma size of SBM}. The implementations of the Fanout, PCNOT, and Toffoli gates can be found in Ref.~\cite{zhang2022quantum}. The core of sparse Boolean memory is to implement an operator $\operatorname{select}(f)$
\begin{equation*}
    \operatorname{select}(f) \equiv \sum_{k=0}^{2^{n_f}-1}\ket{k}\bra{k} \bigotimes_{l=\tilde{n}}^1\left([f(k)]_l \hat{X}+\overline{[f(k)]_l} \hat{\mathbb{I}}_1\right).
\end{equation*}
Here $f$ is an $n_f$-index, $\tilde{n}$-word, $s_f$-sparse Boolean function. We start with single-word cases as in \cite{zhang2022quantum}. The transformation can be represented as
\begin{equation*}\sum_{k=0}^{2^{n_f}-1} \sum_{z=0,1} \psi_k\ket{k}\ket{z}\longrightarrow \sum_{k=0}^{2^{n_f}-1} \sum_{z=0,1} \psi_k\ket{k}\ket{z \oplus f(k)}.
\end{equation*}
Following Ref.~\cite{zhang2022quantum}, the single-word algorithm uses three operations on binary trees: Fanout on the $n_f$ index trees $T_l^{\text {idx }}$, Toffoli on the $s_f$ memory trees $T_w^{\text {mem }}$, and PCNOT on the oracle tree $T^{\text {orc }}$. Each operation proceeds layer by layer and applies a constant number of gates to every node of the layer; a tree with $L$ layers has $2^L$ leaves, so the operation uses $O(2^L)$ gates. The index trees have $L_{\mathrm{idx}}\equiv \log_2 s_f$ layers, the memory trees $L_{\mathrm{mem}}\equiv \log_2 n_f$ layers and the oracle tree $L_{\mathrm{mem}}+1$ layers, so one Fanout, one Toffoli and one PCNOT use $O(s_f)$, $O(n_f)$ and $O(n_f)$ gates, respectively, where $r_w$ is the binary string that satisfies $f(r_w)=1$. Summing over the $n_f$ index trees and the $s_f$ memory trees gives $O(s_fn_f)$ gates for the single-word case. Here $T_{k, j}$, $T_{w, k, j}^{\text {mem }}$ and $T_{l,k,j}^{\text {idx }}$ denote the $j$-th qubit in the $k$-th layer of the corresponding binary tree, and $T$ a binary tree with $L$ layers.

In the multi-word case, the basis of the word register can be written as $\ket{z}\equiv\ket{z_n}\cdots\ket{z_2}\ket{z_1}=\bigotimes_{l=n}^1\ket{z_l}$. The multi-word case is implemented in three stages:
\begin{itemize}
    \item Stage 1.
    Duplicate $n_f$ times the index register. The state becomes
    \begin{equation*}
        \ket{\psi_1}=\sum_{k=0}^{2^{n_f}-1} \sum_{z=0}^{2^{\tilde{n}}-1} \psi_{k, z}\ket{k} \bigotimes_{l=\tilde{n}}^1\ket{k}_{I_l}\ket{z_l}.
    \end{equation*}
    Here, $I_l$ is an $n_f$-qubit register to restore the duplicated state. This stage costs $O(n_f)$ elementary gates.
    \item Stage 2.
    The single-word SBM is queried for all$ 1 \leqslant l \leqslant \tilde{n}$ in parallel with $\ket{k}_{I_l}\ket{z_l}$ as the input state. Because every single-word SBM costs $O(s_f n_f)$ gates, the total size of this stage is $O(\tilde{n}s_f n_f)$.
    \item Stage 3.
    Uncompute the duplication in stage 1. This stage costs $O(n)$ gates.
\end{itemize}

So, the size complexity of multi-word SBM is $O(\tilde{n}s_f n_f)$ with an 
$n_f$-index, $\tilde{n}$-word, $s_f$-sparse Boolean function $f$.

\section{Quantum algorithm of wave equation for acoustic pressure and Laplace's tidal equation}\label{section quantum algorithm of acoustic equation and laplace tide equation}
In this section, we demonstrate the specific process of using the above block-encoding algorithm to solve differential equations.

\subsection{The wave equation for acoustic pressure}\label{subsection derivation of wave equation for acoustic pressure}

The wave equation for acoustic pressure in an ideal fluid can be described by the following equation system, which consists of the conservation of mass, Euler's equation (Newton’s second law), and the adiabatic equation of state~\cite{jensen2011computational}, 
\begin{equation}\label{equation: wave equation original}
    \begin{cases}
        \frac{\partial \rho}{\partial \tau} = -\nabla \cdot \rho \mathbf{v}, \\
        \frac{\partial \mathbf{v}}{\partial \tau}+\mathbf{v} \cdot \nabla \mathbf{v}=-\frac{1}{\rho} \nabla p, \\
        p=p_0+\rho^{\prime}[\frac{\partial p}{\partial \rho}]_S+\frac{1}{2}(\rho^{\prime})^2[\frac{\partial^2 p}{\partial \rho^2}]_S+\cdots,
    \end{cases}
\end{equation}
where $\rho$ is the density of the fluid, $\rho'$ is a small perturbation for the density, $\mathbf{v}$ is the particle velocity, $p$ is the acoustic pressure, and the subscript $S$ denotes that the thermodynamic partial derivatives are taken at constant entropy (the subscript $0$ denotes the ambient quantities of the quiescent (time independent) medium). For convenience, denote $c^2 \equiv[\frac{\partial p}{\partial \rho}]_S$, where $c$ will turn out to be the speed of sound in an ideal fluid. The standard form of the wave equation for acoustic pressure can be derived from Eq.~\eqref{equation: wave equation original} by adding some small perturbations to the pressure and density, that is, $p = p_0 +p'$, $\rho = \rho_0+\rho'$, as shown in the following equation:
\begin{equation}\label{equation standard form of wave equation p prime}
    \nabla^2 p' - \frac{1}{c^2}\frac{\partial^2 p'}{\partial \tau^2} = 0.
\end{equation}
For convenience, $p^{\prime}$ is replaced with $p$ in Eq.~\eqref{equation wave eqaution p}. 

The wave equation for acoustic pressure in Eq.~\eqref{equation wave eqaution p} is a partial differential equation with the second derivative of time. Before applying Schr\"odingerization, we need to reduce the derivative of time to the first order and discretize all variables except time.

Let $\mathbf{u}(\tau,\mathbf{x})=\left(p(\tau,\mathbf{x}),\partial_\tau p(\tau,\mathbf{x})\right)^{\rm T}$. Then the wave equation for acoustic pressure associated with the initial condition $\mathbf{u}(0,\mathbf{x})=\mathbf{u}_0(\mathbf{x})$ can be written as a linear first-order PDE system 
\begin{equation}\label{equation generalPDE}
    \begin{cases}
        \frac{\partial \mathbf{u}(\tau,\mathbf{x})}{\partial \tau}= A(\mathbf{x}) \mathbf{u}(\tau,\mathbf{x}),\\
        \mathbf{u}(0,\mathbf{x})=\mathbf{u}_0(\mathbf{x}),
    \end{cases}
\end{equation}
where $\mathbf{x}=(x_1,x_2,x_3)$, $A(\mathbf{x})$ is a time-independent linear operator of the form
\begin{equation*}
    A(\mathbf{x}) = \begin{bmatrix}
        0 & I \\
        c^2\nabla^2 & 0
    \end{bmatrix}.
\end{equation*}

\subsection{Laplace's tidal equation}\label{subsection Laplace's tidal equation}

Laplace's tidal equations, Eq.~\eqref{equation tidal}, describe the linear oscillations of a thin, homogeneous layer of fluid covering a rotating sphere, and follow from the shallow-water equations. 
\begin{equation}
\begin{cases}
\partial_\tau u-2\Omega\sin\theta\,v+\dfrac{1}{R\cos\theta}\,\partial_\lambda\eta=0,\\[6pt]
\partial_\tau v+2\Omega\sin\theta\,u+\dfrac{1}{R}\,\partial_\theta\eta=0,\\[6pt]
\partial_\tau\eta+\dfrac{gH}{R\cos\theta}\bigl(\partial_\lambda u+\partial_\theta(\cos\theta\,v)\bigr)=0,
\end{cases}
\label{equation tidal}
\end{equation}

where $(\lambda,\theta)$ are spherical coordinates ($\lambda$ is the longitude and $\theta$ the latitude). $u$ and $v$ are the zonal (eastward) and meridional (northward) components of the horizontal velocity, $\eta$ is the geopotential height of the free surface, that is, the surface displacement multiplied by the gravitational acceleration $g$, $\Omega$ is the angular velocity of the rotation of the sphere, $\theta\in(-\pi/2,\pi/2)$ is the latitude,
$\lambda\in[0,2\pi)$ is the longitude, $R$ is the radius of the sphere, and $H$ is the equivalent depth of the layer, that is, the mean thickness of the equivalent barotropic layer
under consideration. The quantity $f=2\Omega\sin\theta$ is the Coriolis parameter. The first two equations of \eqref{equation tidal} are the momentum equations, that is, Newton's second law
written in the rotating frame, and the third one is the continuity equation for a layer of constant mean depth $H$. The fields are periodic in $\lambda$, and $u$, $v$, $\eta$ are required to be bounded and smooth at the poles $\theta=\pm\pi/2$, where the coefficients $1/\cos\theta$ become singular.

With
\begin{equation*}\mathbf{u}(\tau,\lambda,\theta)=\bigl(u(\tau,\lambda,\theta),\,v(\tau,\lambda,\theta),\,\eta(\tau,\lambda,\theta)\bigr)^{\mathrm T},
\end{equation*}
the system \eqref{equation tidal} can be transformed into a form similar to Eq.~\eqref{equation generalPDE}:
\begin{equation*}\begin{cases}
\frac{\partial \mathbf{u}(\tau,\lambda,\theta)}{\partial \tau}=A(\lambda,\theta)\,\mathbf{u}(\tau,\lambda,\theta),\\[2pt]
\mathbf{u}(0,\lambda,\theta)=\mathbf{u}_0(\lambda,\theta).
\end{cases}
\end{equation*}
Here $A(\lambda,\theta)$ is the time-independent linear operator
\begin{equation}
A(\lambda,\theta)=
\begin{bmatrix}
0 & f & -\dfrac{1}{R\cos\theta}\,\partial_\lambda\\[10pt]
-f & 0 & -\dfrac{1}{R}\,\partial_\theta\\[10pt]
-\dfrac{gH}{R\cos\theta}\,\partial_\lambda
& -\dfrac{gH}{R\cos\theta}\,\partial_\theta\cos\theta\,\cdot & 0
\end{bmatrix},
\label{eq:tideA}
\end{equation}
in which $f=2\Omega\sin\theta$ stands for the operator of multiplication by $f$, and $\partial_\theta\cos\theta\,\cdot$ denotes the operator $v\mapsto\partial_\theta(\cos\theta
v)$. 

\subsection{Schr\"odingerization \cite{jin2024quantum}}\label{subsection shrodingerisation}

For the ODE system like Eq.~\eqref{equation generalPDE}, it can be transformed into a Schr\"odinger-like equation by using the method of Schr\"odingerization. Let
\begin{equation*}
    H_1=\frac{A+A^{\dagger}}{2},
    \quad
    H_2=\frac{A-A^{\dagger}}{2\imath}.
\end{equation*}
Here, $\imath$ is the imaginary unit. $H_1$, $H_2$ are Hermitian, and $H_1 +\imath H_2 = A$.

Schr\"odingerization introduces a new variable $\xi\geq 0$ and a warped phase transformation, 
\begin{equation*}
    \mathbf{w}(\tau,\xi) = e^{-\xi}\mathbf{u}(\tau).
\end{equation*}
Derivation of $\mathbf{w}(\tau,\xi)$ with respect to $\tau$ and $\xi$, respectively, gives 
\begin{equation*}
    \frac{\partial \mathbf{w}(\tau,\xi)} {\partial \tau} = e^{-\xi}\frac{\partial \mathbf{u}(\tau)}{\partial \tau},\quad 
    \frac{\partial \mathbf{w}(\tau,\xi)} {\partial \xi} = -e^{-\xi}\mathbf{u}(\tau) = -\mathbf{w}(\tau,\xi).
\end{equation*}
Thus, Eq.~\eqref{equation generalPDE} is equivalent to
\begin{equation*}
    \begin{cases}
        \frac{\partial \mathbf{w}(\tau,\xi)}{\partial \tau} = -H_1 \frac{\partial \mathbf{w}(\tau,\xi)}{\partial \xi} + \imath  H_2 \mathbf{w}(\tau,\xi),\\
        \mathbf{w}(0,\xi) = e^{-\xi}\mathbf{u}_0.
    \end{cases}
\end{equation*}

To obtain the Schr\"odinger-like equation, one can employ Fourier spectral discretization in the $\xi$ direction. The initial condition is evenly extended, 
$$\mathbf{w}(0, \xi)=\exp (-|\xi|) \mathbf{u}_0,$$ 
and the domain of $\xi$ is restricted to $[-L \pi, L \pi]$ to proceed. 

Discretize the interval $[-L\pi,L\pi]$ with a set of grid points $\xi_j$, where
\begin{equation*}
    \xi_j=-L\pi+j\frac{2L\pi}{N}, \quad j=0,\cdots,N,
\end{equation*}
and set the single variable basis functions as $\{\phi_i(x)=\mathrm{e}^{\imath \mu_i x}\}_{i=0}^{N-1}$, where $\mu_i=\frac{i-N/2}{L}$. The first $N$ points are selected for the demand of the spectral method. The discrete approximation of $\mathbf{w}(\tau, \xi)$ in one dimension is 
\begin{equation*}
    \mathbf{w}(\tau, \xi)\approx\sum_{i=0}^{N-1} c_i(\tau) \phi_i(\xi),
\end{equation*}
Take the derivative of $\mathbf{w}(\tau, \xi)$ in $\xi$ direction and substitute 
$\xi=\xi_j, j=0,1, \cdots, N-1$ into the equation. One can get the following relation,
\begin{equation}\label{equation discrete P}
    \hat{P}_{\xi}^{\mathrm{d}} \mathbf{w}=\Phi D_\mu \Phi^{-1} \mathbf{w},
\end{equation}
where $\hat{P}_{\xi}^{\mathrm{d}}$ is the discrete form of the momentum operator $\hat{P}_{\xi}=-\imath\frac{\partial}{\partial \xi}$, $\Phi$ is an $N\times N$ matrix whose elements belong to $\{\phi_i(\xi_j)\}_{i,j =0,1, \dots N-1}$, and $D_\mu$ is an $N\times N$ diagonal matrix whose diagonal elements are $\mu_i$.

With Eq.~\eqref{equation discrete P} and a change of variables  $$\tilde{\mathbf{w}}_h=\left(I_n \otimes \Phi^{-1}\right) \mathbf{w}_h,$$ where $\mathbf{w}_h(\tau)=(\mathbf{w}(\tau, \xi_0), \mathbf{w}(\tau, \xi_1), \cdots, \mathbf{w}(\tau, \xi_{N-1}))^T=\mathbf{u}(\tau) (e^{-|\xi_0|},\cdots,e^{-|\xi_{N-1}|})$, we can get
\begin{equation}\label{equation final shordinger-like equation}
\left\{\begin{array}{l}
\frac{d \tilde{\mathbf{w}}_h}{d \tau} =-\imath\left(H_1 \otimes D_{\mu}-H_2 \otimes I\right) \tilde{\mathbf{w}}_h, \\
\tilde{\mathbf{w}}_h(0)=\left(I \otimes \Phi^{-1} \right) \mathbf{w}_h(0).
\end{array}\right.
\end{equation}
One can verify that $\hat{H}= H_1\otimes D_{\mu}-H_2 \otimes I $ is a Hermitian operator. Eq.~\eqref{equation final shordinger-like equation} is the final Schr\"odinger-like equation with the Hamiltonian $\hat{H}$, which can be effectively solved by quantum Hamiltonian simulation algorithms.

\subsection{Hamiltonian simulation with GQSP \cite{motlagh2024generalized}}\label{subsection hamiltonian simulation of acoustic equation}

A Hamiltonian simulation algorithm called general quantum signal processing (GQSP) and the block-encoding of block matrices can be used to solve the Schr\"odinger-like equation.

Suppose that we already have the block-encoding $U_{\hat H}$ which satisfies $\bra{0} U_{\hat H}\ket{0}=\hat{H}$. With one more qubit and one query of controlled-$U_{\hat H}$ and controlled-$U_{\hat H}^{\dagger}$, one can implement the signal operator $U_{s}\equiv e^{\imath \hat{H}}$ according to  \cite{low2019hamiltonian}.

Define the controlled signal operator
$$
A = (\ket{0}\bra{0} \otimes U_s) + (\ket{1}\bra{1} \otimes I),
$$
and arbitrary single-qubit rotations $R(\theta,\phi,\lambda)$ as
$$
R(\theta,\phi,\lambda) = 
\begin{pmatrix}
e^{\imath(\lambda+\phi)}\cos(\theta) & e^{\imath\phi}\sin(\theta) \\
e^{\imath\lambda}\sin(\theta) & -\cos(\theta)
\end{pmatrix} \otimes I .
$$

\begin{lemma}[Generalized Quantum Signal Processing, {\cite[Lemma 2]{motlagh2024generalized}}]\label{lemma GQSP}
For any $d\in\mathbb N$, there exist phases $\vec\theta,\vec\phi\in\mathbb R^{d+1}$ and $\lambda\in\mathbb R$ such that
$$
\left( \prod_{j=1}^{d} R(\theta_j,\phi_j,0) \, A \right) R(\theta_0,\phi_0,\lambda)
=
\begin{pmatrix}
P(U_s) & \cdot \\
Q(U_s) & \cdot
\end{pmatrix}
$$
if and only if
\begin{enumerate}
    \item $P,Q \in \mathbb C[x]$ with $\deg(P),\deg(Q) \le d$;
    \item for all $x\in\mathbb T = \{x\in\mathbb C: |x|=1\}$, $|P(x)|^2 + |Q(x)|^2 = 1$.
\end{enumerate}
\end{lemma}

To simulate $e^{-\imath\hat{H} \tau}$ using GQSP, we choose a polynomial $P$ of degree
$$
d = O\!\left( \alpha \tau + \frac{\log(1/\epsilon)}{\log\log(1/\epsilon)} \right)
$$
that approximates $e^{-\imath\alpha \tau x}$ on $[-1,1]$ up to error $\epsilon$, where $\alpha$ is the subnormalization of the block-encoding of $\hat H$.  
By Lemma~\ref{lemma GQSP}, this yields a quantum circuit using $d$ queries to the controlled block-encoding (and its inverse) which implements a block-encoding of $P(\hat{H}/\alpha) \approx e^{-\imath\alpha \tau \hat{H}/\alpha} = e^{-\imath\hat{H} \tau}$.  

The overall query complexity for Hamiltonian simulation is therefore
\[
O\!\left( \alpha \tau + \frac{\log(1/\epsilon)}{\log\log(1/\epsilon)} \right),
\]
which matches the optimal scaling up to logarithmic factors.  
Combining this with the block-encodings of $\hat H$ constructed in Theorems~\ref{theorem: block-encoding of block-sparse matrix with sub} and~\ref{theorem block-encoding with classification of blocks} give a complete Hamiltonian simulation algorithm for the Schr\"odinger-like equation~\eqref{equation final shordinger-like equation}.

\end{document}